\documentclass[aps,prapplied,reprint,amsmath,amssymb,superscriptaddress]{revtex4-2}

\usepackage{graphicx}
\usepackage{mathrsfs}
\usepackage{siunitx}
\usepackage{xcolor}
\usepackage[caption=false]{subfig}
\usepackage{tikz}
\usetikzlibrary{circuits.ee.IEC}
\usepackage[hidelinks]{hyperref}

\newcommand{\Resp}{\mathscr{R}}      
\newcommand{\Rth}{\mathcal{R}}       
\DeclareSIUnit\wn{cm^{-1}}
\newcommand{\rtHz}{\sqrt{\mathrm{Hz}}}

\begin{document}

\title{Balanced photothermal infrared spectroscopy with thermoresistive silicon nitride membranes}

\author{Hajrudin Be\v{s}i\'{c}}
\email{hajrudin.besic@tuwien.ac.at}
\affiliation{Institute of Sensor and Actuator Systems, TU Wien, Gusshausstrasse 27-29, 1040 Vienna, Austria}
\affiliation{Invisible-Light Labs GmbH, Taubstummengasse 11, 1040 Vienna, Austria}
\author{Jelena Timarac-Popovi\'{c}}
\affiliation{Institute of Sensor and Actuator Systems, TU Wien, Gusshausstrasse 27-29, 1040 Vienna, Austria}
\affiliation{Invisible-Light Labs GmbH, Taubstummengasse 11, 1040 Vienna, Austria}
\author{Kostas Kanellopulos}
\affiliation{Institute of Sensor and Actuator Systems, TU Wien, Gusshausstrasse 27-29, 1040 Vienna, Austria}
\author{Silvan Schmid}
\affiliation{Institute of Sensor and Actuator Systems, TU Wien, Gusshausstrasse 27-29, 1040 Vienna, Austria}

\date{\today}

\begin{abstract}
Nanomechanical photothermal infrared (IR) spectroscopy achieves picogram sensitivity but requires a vacuum environment and resonance-frequency tracking. Here, we use silicon nitride membranes and trampolines with integrated gold resistors as a combined sample carrier and thermoresistive detector with a simple voltage readout. The beam of an external-cavity quantum cascade laser is split inside the measurement chamber between the sample chip and a platinum-coated reference chip, and the ratio of the two signals gives the spectrum. This balanced scheme removes the laser power envelope and most of the water-vapor lines, which reduces the roughness of a single spectrum by a factor of up to 3.4. The chips are 12 to 20 times less sensitive than a nanomechanical resonator, but the laser power compensates, giving a limit of detection for polystyrene of \SI{3.8}{\pico\gram} in vacuum and \SI{215}{\pico\gram} at atmospheric pressure.
\end{abstract}

\maketitle

\section{Introduction}

In photothermal infrared (IR) spectroscopy, the analyte is deposited directly onto a thermal transducer, and the optical power absorbed by the analyte is measured through the heating of the transducer \cite{west2023photothermal}. This distinguishes it from transmission spectroscopy, where a detector measures the radiation that is transmitted, reflected, or emitted by the sample. Cooled and uncooled photodetectors such as HgCdTe and InGaAs set the benchmark for IR detection in terms of noise equivalent power (NEP) and response time \cite{rogalski2019infrared}, and resonant IR detectors based on aluminum nitride reach competitive sensitivities under ambient conditions \cite{hui2016plasmonic,tao2021dual,gulseren2026high,benayed2026vacuum}. None of these detectors carries the sample. A photothermal transducer has to be a sample carrier and a thermal detector at the same time.

Nanomechanical silicon nitride (SiN) resonators fulfill both roles. Absorbed power heats the resonator and detunes its resonance frequency \cite{silvanbook2nd,piller2020thermal,Besic2024Optimized}. Such resonators detect IR radiation with picowatt sensitivity \cite{piller2022thermal,martini2025uncooled,Zhang2013} and reach picogram sensitivity in photothermal spectroscopy \cite{west2023photothermal,kanellopulos2023nanomechanical,timarac2026picogram}. Their operation has three practical constraints. First, they require vacuum to eliminate gas damping \cite{silvanbook2nd,reinhardt2024self}. Second, the resonance frequency has to be tracked, either with a phase-locked loop or with a self-sustained oscillator and a frequency counter \cite{hajrudinSSO,hajrudin_FC,bevsic2024diss}. Third, at high optical power, heating relaxes the tensile stress, which lowers the quality factor, destabilizes the frequency tracking, and makes the response nonlinear. Nanomechanical resonators are therefore well matched to weak thermal sources, as in nanoelectromechanical Fourier-transform IR spectroscopy (NEMS-FTIR) \cite{timarac2026picogram}, but they cannot make full use of the milliwatt-level power of an external-cavity quantum cascade laser (EC-QCL).

A resistor on the same suspended SiN structure offers a simpler readout. The temperature increase is measured as a resistance change, as in a bolometer \cite{rogalski2019infrared}. Recording the photothermal spectrum of an analyte that sits directly on an electrically read thermal detector has been realized with 
nanowires and nanoscale thermocouples \cite{prashanthi2015photothermal,zhao2023ultrasensitive}. These works address molecules adsorbed from the gas phase, and none of them uses a reference detector. To our knowledge, a thermoresistive membrane has not been used as a carrier for quantitatively deposited, nonvolatile samples, which is the application of nanomechanical photothermal spectroscopy \cite{west2023photothermal,timarac2026picogram}.

In this application, the readout is a voltage measurement without any control or feedback circuitry, and it works at atmospheric pressure. The price is the Johnson and $1/f$ noise of the resistor, which the nanomechanical frequency readout avoids \cite{silvanbook2nd}. With an EC-QCL as light source, the available optical power can compensate this lower detector sensitivity. However, the output power of an EC-QCL varies strongly with wavenumber and fluctuates in time, from step to step and from pulse to pulse \cite{wysocki2005widely,akhgar2020next}. In transmission spectroscopy, this is addressed with balanced detection \cite{akhgar2020next}.

Here, we combine both elements. We present thermoresistive SiN membrane and trampoline chips with gold resistors arranged in a Wheatstone bridge and operate them in a balanced photothermal scheme: the unfocused EC-QCL beam is split inside the measurement chamber between the sample chip and a platinum-coated reference chip, and the spectrum is obtained from the ratio of the two signals. We characterize the responsivity and noise of the chips in vacuum and at atmospheric pressure, and quantify how the reference chip affects the spectral roughness, the random noise over time, and the peak repeatability. Finally, we determine the limit of detection (LoD) for polystyrene (PS) nanoparticles and compare it with NEMS-FTIR.

\section{Concept and devices}

\subsection{Balanced photothermal scheme}\label{sec:scheme}

\begin{figure}
    \centering
    \includegraphics[width=0.75\columnwidth]{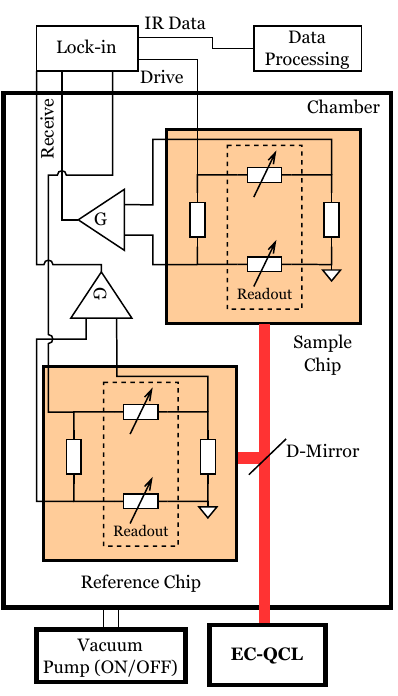}
    \caption{Balanced photothermal EC-QCL spectroscopy. The sample chip and a Pt-coated reference chip without sample are mounted in the same chamber, which is evacuated or vented to atmospheric pressure. A D-shaped mirror splits the unfocused EC-QCL beam roughly in half between the two chips. Each chip is read out as a Wheatstone bridge with an instrumentation amplifier (gain $G$) and a lock-in amplifier; both signals are recorded simultaneously.}
    \label{fig:setup}
\end{figure}

Figure~\ref{fig:setup} shows the setup. The sample chip and the reference chip are mounted in the same chamber, which is either evacuated with a turbo pump to a pressure between \SI{e-5}{\milli\bar} and \SI{e-4}{\milli\bar} or vented to atmospheric pressure. The beam of a pulsed EC-QCL enters the chamber through a window. The beam is not focused, so that the perforated sampling area of each chip is illuminated approximately uniformly. This corresponds to the intended use with exchangeable chips, where a focused beam would make the signal sensitive to positioning offsets of a few micrometers. A D-shaped mirror placed in the beam splits it roughly in half: one half illuminates the sample chip, and the other half is reflected onto the reference chip. Because the beam is split inside the chamber, both chips see the same laser pulses and the same absorption along the common beam path.

The EC-QCL wavenumber $\tilde{\nu}$ is swept stepwise. At each wavenumber $\tilde{\nu}_k$, the laser is switched on and off once, and the step amplitude $\Delta V(\tilde{\nu}_k)$ of the bridge signal between the off and the on state constitutes one spectral point. This differencing suppresses drift and $1/f$ noise below the switching frequency. The power-corrected spectrum is the ratio of the step amplitudes of the sample chip (S) and the reference chip (R) recorded in the same scan,
\begin{equation}
    V_\mathrm{n}(\tilde{\nu}_k)=\frac{\Delta V_\mathrm{S}(\tilde{\nu}_k)}{\Delta V_\mathrm{R}(\tilde{\nu}_k)}.
    \label{eq:ratio}
\end{equation}
The reference chip carries a broadband Pt thin-film absorber \cite{piller2022thermal, martini2025uncooled}, so that $\Delta V_\mathrm{R}$ follows the laser power that arrives at the chips.

\subsection{Thermoresistive chips}\label{sec:chips}

\begin{figure}
    \centering
    \captionsetup[subfigure]{position=top,singlelinecheck=off,justification=raggedright}
    \subfloat[]{\includegraphics[width=0.62\columnwidth]{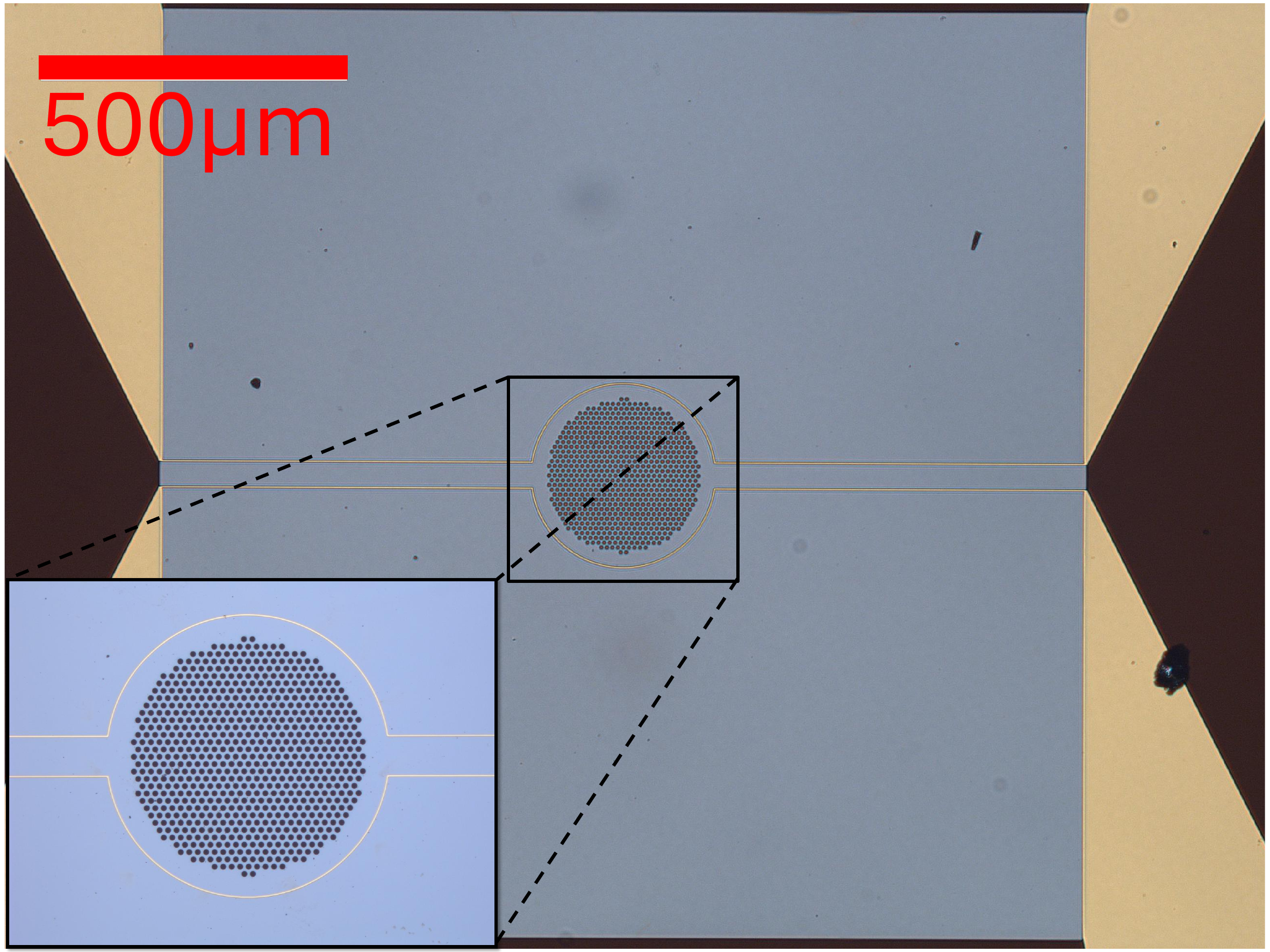}\label{fig:chip_m}}

    \subfloat[]{\includegraphics[width=0.62\columnwidth]{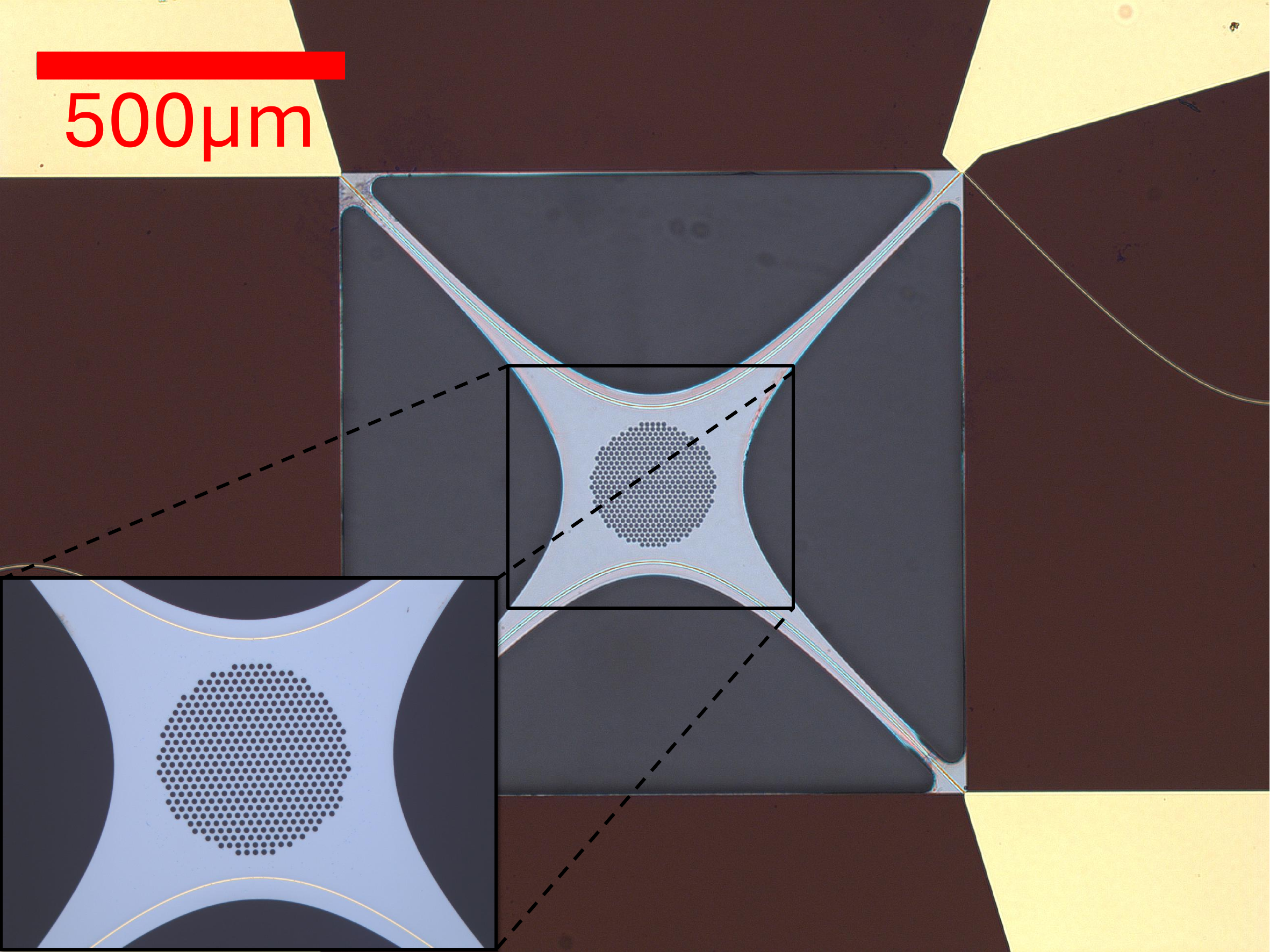}\label{fig:chip_t}}

    \subfloat[]{%
    \begin{tikzpicture}[circuit ee IEC]
        \def\vDist{1.8}
        \def\hDist{2.6}
        \draw (0,0) node[ground,rotate=-90]{};
        \draw (0,0) to [current source = {info = $P_\mathrm{a}$}] (0,\vDist)
        node[contact, label={[label]135:$\Delta T_\mathrm{perf}$}]{}
        to [resistor = {info = $\Rth_\mathrm{perf}$}] (\hDist,\vDist)
        node[contact, label={[label distance=0.1cm]45:$\Delta T_\mathrm{el}$}]{}
        to [resistor = {info = $\Rth_{\mathrm{el}}$}] (\hDist,0) node[ground,rotate=-90]{};
        \draw (0,\vDist) -- (0,1.5*\vDist) to [resistor = {info = $\Rth_{\mathrm{rad}}$}] (\hDist,1.5*\vDist) node[ground,rotate=0]{};
        \draw (0,\vDist) -- (0,2*\vDist) to [resistor = {info = $\Rth_{\mathrm{gas}}$}] (\hDist,2*\vDist) node[ground,rotate=0]{};
        \draw (\hDist,\vDist) to (1.5*\hDist,\vDist)
        to [resistor = {info = $\Rth_{\mathrm{m}}$}] (1.5*\hDist,0) node[ground,rotate=-90]{};
    \end{tikzpicture}\label{fig:circuit}}
    \caption{Thermoresistive chips. (a) Micrograph of the membrane chip M1250 and (b) of the trampoline chip T1000, with highlighted Au electrodes. The insets show the perforated sampling area. (c) Thermal equivalent circuit. The absorbed power $P_\mathrm{a}$ heats the perforated area (thermal resistance $\Rth_\mathrm{perf}$) and flows to the frame through the Au electrodes ($\Rth_\mathrm{el}$) and through the SiN membrane or tethers ($\Rth_\mathrm{m}$). $\Rth_\mathrm{rad}$ and $\Rth_\mathrm{gas}$ describe the losses of the heated area to the surroundings by radiation and through the gas. The ground symbols denote thermal reservoirs at the ambient temperature $T_0$.}
    \label{fig:chips}
\end{figure}

We use two chip designs, a membrane and a trampoline (Fig.~\ref{fig:chips}). Both are made from \SI{50}{\nano\meter} thick low-stress SiN grown by low-pressure chemical vapor deposition, following the process developed for our nanomechanical detectors \cite{piller2022thermal}. The Au electrodes are \SI{200}{\nano\meter} thick and \SI{2}{\micro\meter} wide. Each chip has four resistors of about \SI{250}{\ohm}, two sensing resistors on the suspended structure and two reference resistors on the frame, which are connected as a Wheatstone bridge.

The membrane chip (M1250) is a square membrane with a side length of $L=\SI{1250}{\micro\meter}$. Its center contains a \SI{250}{\micro\meter} wide perforated sampling area with holes of \SI{6}{\micro\meter} diameter and \SI{3}{\micro\meter} separation. The sensing electrodes encircle the sampling area. The trampoline chip (T1000) has a window size of $L=\SI{1000}{\micro\meter}$ and a central area of approximately $\SI{300}{\micro\meter}\times\SI{300}{\micro\meter}$ with a perforated area of \SI{200}{\micro\meter} diameter. Four tethers connect the central area to the frame. They follow a B\'ezier curve and narrow to a minimum width of \SI{27}{\micro\meter} close to the frame. This shape approximately follows lines of equal tensile stress and avoids abrupt changes in cross-section, which improves fabrication yield and mechanical robustness. The reference chip (M1250PT) has the M1250 design, carries no sample, and is coated on its backside with a \SI{5}{\nano\meter} thick Pt layer with an absorptance of about 0.5 in the mid-IR \cite{piller2022thermal,martini2025uncooled}.


Figure~\ref{fig:circuit} shows the thermal equivalent circuit of the chips for an absorbed power $P_\mathrm{a}$. Gold conducts heat much better than SiN, so the electrodes act as heat sinks on the suspended structure. On the membrane, the electrodes encircle the sampling area, thereby confining the heated region and limiting its radiative and gas-mediated losses. The temperature increase of the electrodes follows from the circuit as
\begin{equation}
    \Delta T_\mathrm{el} = P_\mathrm{a}\,
    \frac{\Rth_\mathrm{loss}\,\Rth_\mathrm{frame}}
         {\Rth_\mathrm{loss}+\Rth_\mathrm{perf}+\Rth_\mathrm{frame}},
    \label{eq:dTel}
\end{equation}
with $\Rth_\mathrm{loss}=\Rth_\mathrm{rad}\parallel\Rth_\mathrm{gas}$ for the losses of the heated area to the surroundings and $\Rth_\mathrm{frame}=\Rth_\mathrm{el}\parallel\Rth_\mathrm{m}$ for the path to the frame. A high responsivity therefore requires large thermal resistances of the electrodes and of the membrane, and small losses to the surroundings. The individual resistances are given in the Supplemental Material, Sec.~S1.

\subsection{Figures of merit}\label{sec:fom}

A temperature increase $\Delta T_\mathrm{el}$ of the two sensing resistors changes their resistance by $\Delta R = R_0\alpha_\mathrm{TCR}\Delta T_\mathrm{el}$, where $R_0$ is the resistance and $\alpha_\mathrm{TCR}$ the temperature coefficient of resistance. The four resistors form a Wheatstone bridge in half-bridge configuration, with the two sensing resistors in opposite arms. For a drive voltage $V_\mathrm{d}$ and $\Delta R\ll R_0$, the output voltage is \cite{schrufer2018elektrische}
\begin{equation}
    V_\mathrm{b} = \frac{V_\mathrm{d}}{2}\frac{\Delta R}{R_0}.
    \label{eq:bridge}
\end{equation}
The electrode temperature follows the absorbed power $P_\mathrm{a}$ with a first-order thermal response, $\Delta T_\mathrm{el}(f) = \beta\Rth P_\mathrm{a}(f)/(1+\mathrm{i}2\pi f\tau_\mathrm{th})$, with the thermal resistance $\Rth$, the thermal time constant $\tau_\mathrm{th}$, and a factor $\beta$ that reduces the total to the effective temperature increase of the resistors \cite{rogalski2019infrared}. In the static limit, $\beta\Rth$ is the fraction in Eq.~(\ref{eq:dTel}). The responsivity of the bridge is then
\begin{equation}
\begin{split}
    \Resp(f) &= \frac{V_\mathrm{b}(f)}{P_\mathrm{a}(f)} = \frac{V_\mathrm{d}\,\Resp_0}{1+\mathrm{i}2\pi f \tau_\mathrm{th}},\\
    \Resp_0 &= \frac{\alpha_\mathrm{TCR}\beta\Rth}{2}.
\end{split}
    \label{eq:resp}
\end{equation}
We refer to $\Resp_0$ as the static responsivity. It separates the device response from the chosen drive voltage and is used below to compare geometries and pressure conditions.

The voltage noise of the bridge is the sum of the Johnson noise of the resistors, their $1/f$ noise in the form of Hooge \cite{HOOGE197614,Rev.Exces.noise}, and the noise $S_\mathrm{amp}$ of the amplifier,
\begin{equation}
    S_V(f) = 4k_\mathrm{B}TR_0 + \frac{\gamma}{N_\mathrm{c}}\frac{V_\mathrm{d}^2}{f} + S_\mathrm{amp},
    \label{eq:noise}
\end{equation}
with the Boltzmann constant $k_\mathrm{B}$, the temperature $T$, the Hooge parameter $\gamma$, and the number of charge carriers $N_\mathrm{c}$. The noise equivalent power follows as \cite{silvanbook2nd}
\begin{equation}
\begin{split}
    \mathrm{NEP}(f) &= \frac{\sqrt{S_V(f)}}{|\Resp(f)|}\\
    &= \frac{\left|1+\mathrm{i}2\pi f\tau_\mathrm{th}\right|}{\Resp_0}
    \sqrt{\frac{4k_\mathrm{B}TR_0+S_\mathrm{amp}}{V_\mathrm{d}^2}+\frac{\gamma}{N_\mathrm{c}f}}.
\end{split}
    \label{eq:nep}
\end{equation}
The white-noise term decreases with the drive voltage. The $1/f$ term is independent of it, because the signal and the $1/f$ noise amplitude both scale linearly with $V_\mathrm{d}$. Once the drive voltage is high enough, the $1/f$ noise of the resistors sets the sensitivity, and the NEP has a minimum near the thermal cutoff frequency $f_\mathrm{th}=(2\pi\tau_\mathrm{th})^{-1}$.

For spectroscopy, the relevant figure of merit is the limit of detection \cite{timarac2026picogram},
\begin{equation}
    \mathrm{LoD} = \frac{3\,\sigma_\mathrm{baseline}}{h(\tilde{\nu}_\mathrm{peak})/m_\mathrm{sample}},
    \label{eq:lod}
\end{equation}
where $\sigma_\mathrm{baseline}$ is the noise of the spectrum in a baseline region, $h(\tilde{\nu}_\mathrm{peak})$ the baseline-corrected peak height, and $m_\mathrm{sample}$ the deposited mass. The peak repeatability is the relative standard deviation ($1\sigma$) of the peak height over repeated spectra.

We use two measures for the noise of a spectrum. The repeat noise $\sigma_\mathrm{baseline}$ is the standard deviation across repeated spectra. It captures the fluctuations from scan to scan, but it is blind to spectral structure that repeats in every scan, such as water-vapor lines. To quantify this structure, we use the spectral roughness within a single spectrum,
\begin{equation}
    \rho_\mathrm{spec} = \frac{1}{h}\sqrt{\frac{1}{N-2}\sum_{j=2}^{N-1}\left(b_{j+1}-2b_j+b_{j-1}\right)^2},
    \label{eq:rough}
\end{equation}
where $b_j$ is the baseline-corrected spectrum at the $N$ points of an analyte-free region and $h$ is the peak height at \SI{1493}{\wn}. The second difference is insensitive to an offset and a linear slope that remain after the baseline correction and responds to features that extend over only a few spectral points, such as water-vapor lines and point-to-point noise. For uncorrelated point-to-point noise with standard deviation $\sigma$, $\rho_\mathrm{spec}=\sqrt{6}\,\sigma/h$. $\rho_\mathrm{spec}$ therefore contains both the repeating structure and the random noise and indicates whether a weak band can be identified in a single spectrum.

\section{Detector characterization}

\subsection{Responsivity}\label{sec:resp}

\begin{figure}
    \centering
    \includegraphics[width=0.9\columnwidth]{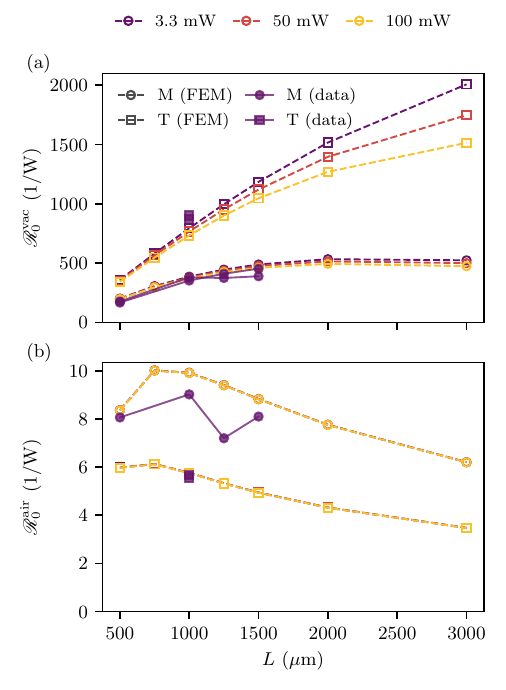}
    \caption{Responsivity. (a) Simulated (empty symbols, dashed lines) and measured (filled symbols, solid lines; HeNe laser at \SI{633}{\nano\meter}) static responsivity of membranes (circles) and trampolines (squares) in vacuum for three input powers $P_0$. $L$ is the side length of the membrane or the window size of the trampoline. (b) Same as (a) at atmospheric pressure.
    }
    \label{fig:resp}
\end{figure}

We simulated the static responsivity with the finite element method (FEM) for membranes and trampolines with sizes $L$ from \SI{500}{\micro\meter} to \SI{3000}{\micro\meter} (Appendix~\ref{app:fem}). For the trampolines, the central area was fixed and the tether length was varied. Figure~\ref{fig:resp}(a) shows the results in vacuum, where heat is transported by conduction and radiation only. For membranes, the responsivity increases with $L$ up to about \SI{1500}{\micro\meter}, because the conductive resistances of the SiN and of the electrodes increase. For larger membranes, radiative loss dominates, and the responsivity saturates and then decreases. The decrease is stronger at higher input power, which reflects the nonlinearity of the Stefan-Boltzmann law. Trampolines follow the same trend at a higher responsivity, since their radiating area is smaller and heat is conducted through four tethers only. With the central area fixed, the onset of radiation-dominated heat transfer shifts to larger $L$, and no plateau is reached in the simulated range.

At atmospheric pressure [Fig.~\ref{fig:resp}(b)], conduction through the gas dominates the heat transfer. The Rayleigh numbers of all simulated structures are between \num{e-3} and \num{e1}, far below the onset of natural convection, so that the Nusselt number is 1 \cite{bergman2011fundamentals,eriksson1997thermal}. Compared with vacuum, the responsivity is reduced by a factor of 20 to 100 for membranes and of 50 to 600 for trampolines, and the reduction increases with $L$. For both designs, the responsivity reaches a maximum near $L=\SI{750}{\micro\meter}$. Below this size, it increases linearly with $L$, because the conductive thermal resistance of the electrodes is proportional to their length. Above it, heat loss through the gas dominates, consistent with the decrease in gas-mediated thermal resistance with size (Supplemental Material, Sec.~S1). 
The temperature increase is small enough that the responsivity does not depend on the input power between \SI{3.3}{\milli\watt} and \SI{100}{\milli\watt}; the three simulated curves coincide. In contrast to vacuum, trampolines are less responsive than membranes at atmospheric pressure. In the membrane, the electrodes lie densely around the sampling area, where most of the heat is transferred to the gas, which results in a higher electrode temperature.

From these results, we selected the M1250 membrane and the T1000 trampoline. Both combine a high responsivity in vacuum with a responsivity close to the maximum of their design class at atmospheric pressure.

We measured the responsivity with a HeNe laser at \SI{633}{\nano\meter}, focused onto the center of the chips. At this wavelength, the absorptance of \SI{50}{\nano\meter} thick low-stress SiN is known, $\alpha_\mathrm{SiN}\approx\num{5e-3}$ \cite{kanellopulos2024stress}, so that the absorbed power can be quantified. Because the photothermal response depends on the absorbed power only, the static responsivity determined at \SI{633}{\nano\meter} also applies to power absorbed by a sample in the mid-IR. Of the input power $P_0\approx\SI{0.27}{\milli\watt}$, a fraction of \SI{40}{\percent} passes through the holes of the perforated area ($\alpha_\mathrm{perf}=0.6$). A step in laser power produces a step $V_\mathrm{b}$ in the bridge voltage, which we obtain from the rms lock-in output $V_\mathrm{out}$ as $V_\mathrm{b}=\sqrt{2}\,V_\mathrm{out}/G$. Once the step has settled ($t\gg\tau_\mathrm{th}$), Eq.~(\ref{eq:resp}) reduces to $V_\mathrm{b}=V_\mathrm{d}\Resp_0P_\mathrm{a}$ with $P_\mathrm{a}=\alpha_\mathrm{perf}\alpha_\mathrm{SiN}P_0$, so that
\begin{equation}
    \Resp_0 = \frac{V_\mathrm{b}}{V_\mathrm{d}\,\alpha_\mathrm{perf}\,\alpha_\mathrm{SiN}\,P_0}.
    \label{eq:resp_meas}
\end{equation}

The measured responsivities are shown in Figs.~\ref{fig:resp}(a) and \ref{fig:resp}(b) and listed in Table~\ref{tab:resp}. For the two selected chips, simulation and measurement agree to within \SI{13}{\percent} in vacuum and to within \SI{31}{\percent} at atmospheric pressure, with a thermal conductivity of \SI{1.65}{\watt\per\meter\per\kelvin} for the SiN film \cite{bai2009thermal} and a temperature coefficient of resistance of $\alpha_\mathrm{TCR}=\SI{2.2e-3}{\per\kelvin}$ for Au \cite{anderson2021direct}. At $V_\mathrm{d}=\SI{100}{\milli\volt}$, the low-frequency voltage responsivities $V_\mathrm{d}\Resp_0$ are \SI{39}{\volt/\watt} in vacuum and \SI{0.72}{\volt/\watt} at atmospheric pressure for the M1250 chip, and \SI{87}{\volt/\watt} and \SI{0.57}{\volt/\watt} for the T1000 chip. The pressure thus reduces the responsivity by a factor of 55 for the membrane and of 153 for the trampoline, and the more responsive design changes from the trampoline in vacuum to the membrane at atmospheric pressure.

\begin{table}
\caption{Static responsivity $\Resp_0$ of the chips at atmospheric pressure and in vacuum, simulated and measured with a HeNe laser at \SI{633}{\nano\meter}, and minimal NEP in vacuum. The NEMS value refers to the nanomechanical resonator used for comparison (Sec.~\ref{sec:noise}).}
\label{tab:resp}
\begin{ruledtabular}
\begin{tabular}{lccccc}
 & \multicolumn{2}{c}{Simulation} & \multicolumn{3}{c}{Measurement}\\
Chip & $\Resp_0^\mathrm{air}$ & $\Resp_0^\mathrm{vac}$ & $\Resp_0^\mathrm{air}$ & $\Resp_0^\mathrm{vac}$ & $\mathrm{NEP}_\mathrm{min}^\mathrm{vac}$\\
 & (1/W) & (1/W) & (1/W) & (1/W) & (pW/$\rtHz$)\\
\hline
M1250 & 9.4 & 446 & 7.2 & 393 & 400\\
T1000 & 5.8 & 794 & 5.7 & 868 & 250\\
NEMS & & & & & 20\\
\end{tabular}
\end{ruledtabular}
\end{table}

\subsection{Noise and noise equivalent power}\label{sec:noise}

\begin{figure}
    \centering
    \captionsetup[subfigure]{position=top,singlelinecheck=off,justification=raggedright}
    \subfloat[]{\includegraphics[width=0.9\columnwidth]{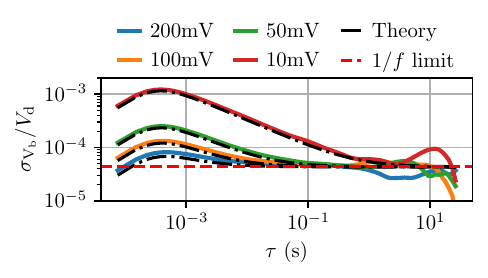}\label{fig:ad}}

    \subfloat[]{\includegraphics[width=0.9\columnwidth]{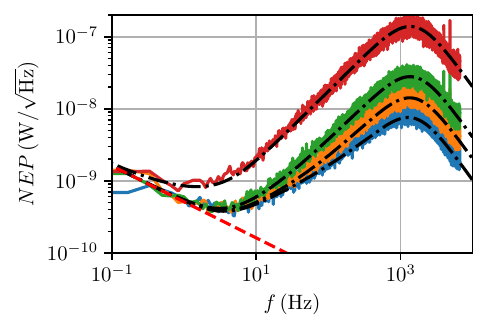}\label{fig:nep}}
    \caption{Noise of the M1250 chip in vacuum. (a) Allan deviation of the bridge voltage normalized to the drive voltage, measured after the amplifier, as a function of the averaging time $\tau$ for different drive voltages, with the model and the $1/f$ limit. (b) NEP for different drive voltages compared with Eq.~(\ref{eq:nep}).}
    \label{fig:noise}
\end{figure}

We recorded the bridge voltage of the M1250 chip in vacuum for one minute at drive voltages between \SI{10}{\milli\volt} and \SI{200}{\milli\volt}. The voltage noise spectra are shown in the Supplemental Material, Sec.~S3. For a resistance of \SI{250}{\ohm}, Johnson noise is $\SI{4.1e-18}{\volt\squared/\hertz}$, and the amplifier adds $S_\mathrm{amp}=\SI{2.25e-18}{\volt\squared/\hertz}$ according to its datasheet. Together, they correspond to a white noise floor of \SI{2.5}{\nano\volt/\sqrt{\hertz}}. The $1/f$ noise is described by Eq.~(\ref{eq:noise}) with $\gamma/N_\mathrm{c}=\num{4e-14}$. For the dimensions of the Au electrodes, this corresponds to $\gamma\approx1$, which is at the upper end of the range from \num{e-6} to 1 reported for thin metal films \cite{HOOGE197614,verbruggen1987correlation}. Amplitude and phase noise of the drive signal appear as common-mode signals at the output of the nominally balanced bridge and are suppressed by the differential readout; only the residual bridge offset converts them into differential voltage noise. We therefore attribute the $1/f$ noise to the Au resistors.

Figure~\ref{fig:ad} shows the Allan deviation of the bridge voltage normalized to the drive voltage. The normalization reveals a $1/f$ limit of approximately \num{4.3e-5} at the amplifier output. Referred to the bridge, this is \num{2.4e-7}, the value expected for the flicker floor $\sqrt{2\ln 2\,\gamma/N_\mathrm{c}}$. The normalized noise floor is thus a property of the resistors and cannot be lowered with the drive voltage.

Figure~\ref{fig:nep} shows the resulting NEP together with Eq.~(\ref{eq:nep}). For drive voltages between \SI{50}{\milli\volt} and \SI{200}{\milli\volt}, the NEP has a minimum of approximately \SI{400}{\pico\watt/\sqrt{\hertz}}. Toward lower frequencies it increases with the $1/f$ noise, and toward higher frequencies with the thermal low-pass response. The model curves give a thermal cutoff frequency of $f_\mathrm{th}\approx\SI{3.7}{\hertz}$, corresponding to $\tau_\mathrm{th}\approx\SI{43}{\milli\second}$. The T1000 chip has a thermal time constant of about \SI{90}{\milli\second} (80 to \SI{100}{\milli\second} in repeated step-response measurements). Assuming the same resistor noise as for the M1250 chip, Eq.~(\ref{eq:nep}) gives a minimum NEP of about \SI{250}{\pico\watt/\sqrt{\hertz}}. The higher responsivity of the trampoline is partly offset by its longer time constant, which shifts the minimum to lower frequencies, where the $1/f$ noise is higher.

For comparison, we measured a nanomechanical resonator, a \SI{1}{\milli\meter} wide and \SI{50}{\nano\meter} thick SiN membrane \cite{hajrudinSSO,hajrudin_FC,Besic2024Optimized}, with the EC-QCL at \SI{1500}{\wn}. The duty cycle was \SI{0.15}{\percent}, corresponding to an optical power of \SI{450}{\micro\watt}. The resonator showed a frequency shift of \SI{75}{\hertz} at a resonance frequency of about \SI{168}{\kilo\hertz}, which yields an NEP of \SI{20}{\pico\watt/\sqrt{\hertz}}. The nanomechanical resonator, a membrane of similar size, is thus about 20 times more sensitive than the M1250 membrane in vacuum and about 1100 times more sensitive than the M1250 membrane at atmospheric pressure. The thermoresistive chips have to make up for this difference with optical power.

\section{Balanced EC-QCL spectroscopy}

All spectroscopy measurements use chips loaded with \SI{10}{\nano\gram} of PS nanoparticles (Appendix~\ref{app:spec}).

\subsection{Spectral normalization}\label{sec:norm}

\begin{figure*}[tb]
    \centering
    \includegraphics[width=\textwidth]{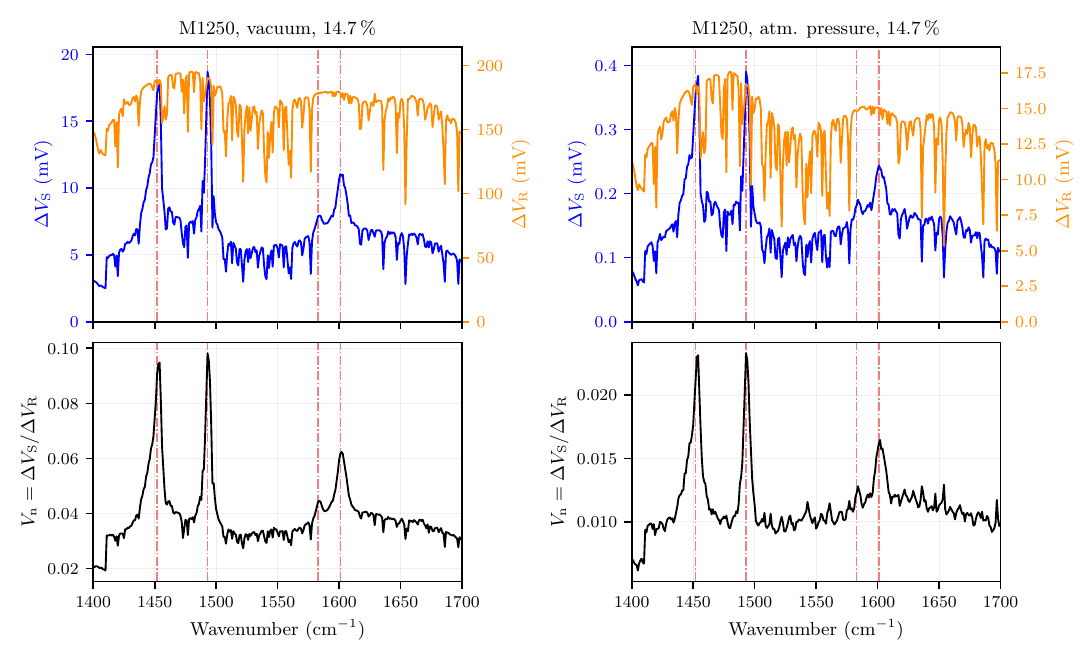}
    \caption{Uncorrected EC-QCL spectra of \SI{10}{\nano\gram} PS measured with the M1250 chip in vacuum (left) and at atmospheric pressure (right). Top: step amplitudes of the sample chip $\Delta V_\mathrm{S}$ (blue, left axis) and of the reference chip $\Delta V_\mathrm{R}$ (orange, right axis) at the lock-in output. Bottom: ratio $V_\mathrm{n}=\Delta V_\mathrm{S}/\Delta V_\mathrm{R}$. No smoothing and no baseline correction are applied. The step size is \SI{1}{\wn}; pressure and duty cycle are given in each panel. Dash-dotted lines: PS absorption bands. The spectra of the T1000 chip are shown in the Supplemental Material, Fig.~S6.}
    \label{fig:raw}
\end{figure*}

Figure~\ref{fig:raw} shows the step amplitudes of the sample and the reference chip between \SI{1400}{\wn} and \SI{1700}{\wn} for the M1250 chip in vacuum and at atmospheric pressure, together with their ratio. The corresponding spectra of the T1000 chip are given in the Supplemental Material, Fig.~S6. Both raw signals follow the wavenumber dependence of the EC-QCL output power and contain the narrow water-vapor absorption lines of the beam path. In the sample signal, the PS bands are superimposed on this envelope. Because both chips are illuminated by the same beam, the envelope and the water-vapor lines largely cancel in the ratio, which shows the PS absorption bands on a slowly varying background. This background is removed with a polynomial baseline.

Table~\ref{tab:spec} quantifies this suppression with the spectral roughness $\rho_\mathrm{spec}$ [Eq.~(\ref{eq:rough})] in the analyte-free region from 1520 to \SI{1540}{\wn}, the same region that is used for the baseline noise of the LoD. Relative to the PS peak height at \SI{1493}{\wn}, the normalization reduces $\rho_\mathrm{spec}$ by a factor of 2.5 in vacuum and of 3.4 at atmospheric pressure for the M1250 chip, and by a factor of 2.8 and 1.5 for the T1000 chip. The smallest reduction is found for the T1000 chip at atmospheric pressure, which has the smallest signal, so that random noise contributes more to the roughness of a single spectrum.

The water-vapor lines are not removed completely, as the residual lines in the ratio of Fig.~\ref{fig:raw} show. A likely cause is the pointing stability of the EC-QCL. The response of a chip depends on the position of the beam on the membrane, because the temperature increase of the electrodes depends on where the power is absorbed relative to the electrodes and the frame, and on the sample chip also on the distribution of the deposited analyte. The D-shaped mirror sends one half of the beam to each chip. A change of the beam direction, between wavenumbers or over time, therefore moves the illuminated areas on the sample and the reference chip differently, and the ratio of the two responses changes. The power envelope and the water-vapor lines then cancel only partially. A second possible cause is a nonlinear response of the reference chip. In vacuum, the responsivity decreases with increasing power [Fig.~\ref{fig:resp}(a)], so that the drop in laser power at a water-vapor line is not reproduced proportionally in $\Delta V_\mathrm{R}$. We cannot distinguish between the two causes with the present data.

\begin{table}[tb]
\caption{Spectral roughness $\rho_\mathrm{spec}$ [Eq.~(\ref{eq:rough})] within a single spectrum, relative to the PS peak height $h$ at \SI{1493}{\wn}, for the uncorrected sample signal $\Delta V_\mathrm{S}$ and for the normalized signal $V_\mathrm{n}$, evaluated between 1520 and \SI{1540}{\wn} ($N=21$) without smoothing for the full spectra of Fig.~\ref{fig:raw} and of the Supplemental Material, Fig.~S6.}
\label{tab:spec}
\begin{ruledtabular}
\begin{tabular}{lccc}
 & \multicolumn{2}{c}{$\rho_\mathrm{spec}$ (\%)} & \\
Configuration & $\Delta V_\mathrm{S}$ & $V_\mathrm{n}$ & Reduction\\
\hline
M1250, vacuum, \SI{14.7}{\percent} & 9.6 & 3.9 & 2.5\\
M1250, atm. pressure, \SI{14.7}{\percent} & 12.6 & 3.7 & 3.4\\
T1000, vacuum, \SI{9}{\percent} & 5.5 & 2.0 & 2.8\\
T1000, atm. pressure, \SI{14.7}{\percent} & 6.9 & 4.6 & 1.5\\
\end{tabular}
\end{ruledtabular}
\end{table}

\begin{figure}
    \centering
    \captionsetup[subfigure]{position=top,singlelinecheck=off,justification=raggedright}
    \subfloat[]{\includegraphics[width=0.9\columnwidth]{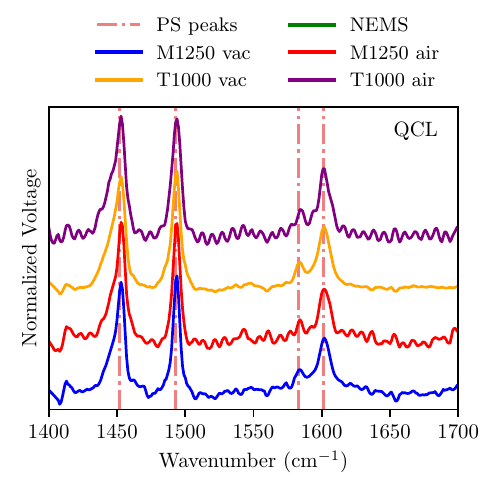}\label{fig:spec_qcl}}

    \subfloat[]{\includegraphics[width=0.9\columnwidth]{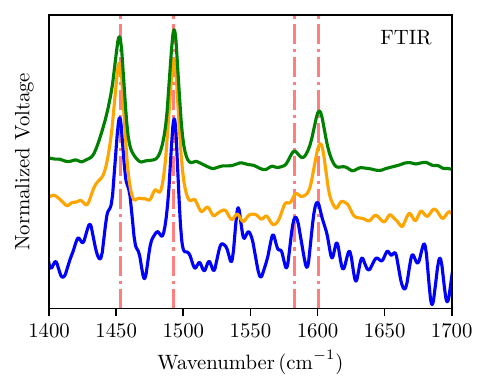}\label{fig:spec_ftir}}
    \caption{Spectra of \SI{10}{\nano\gram} PS nanoparticles, normalized to the band at \SI{1493}{\wn} and vertically offset. (a) Balanced EC-QCL spectra recorded with the thermoresistive chips in vacuum and at atmospheric pressure. (b) FTIR spectra recorded in vacuum with the thermoresistive chips and with a nanomechanical resonator. Dash-dotted lines: PS absorption bands.}
    \label{fig:spectra}
\end{figure}

Figure~\ref{fig:spec_qcl} shows the resulting spectra of both chips in vacuum and at atmospheric pressure. The dash-dotted lines mark the PS bands at \SI{1452}{\wn} (C--H bending of the aliphatic backbone) and at 1493, 1583, and \SI{1601}{\wn} (aromatic C--C stretching) \cite{timarac2026picogram}. The normalization is required to obtain correct relative peak heights over the full spectrum: without it, the relative peak heights are weighted with the laser power at the respective wavenumber, and the water-vapor lines appear as spurious features.

\subsection{Comparison with a thermal source}\label{sec:comparison}

Figure~\ref{fig:spec_ftir} shows FTIR spectra of the same PS load, recorded in vacuum with the thermoresistive chips and with a nanomechanical resonator in place of the internal detector of the spectrometer. With the weak thermal source, the thermoresistive chips have a substantially lower signal-to-noise ratio than the nanomechanical resonator, as expected from their NEP.

\subsection{Noise under illumination}\label{sec:illum}

\begin{figure}
    \centering
    \includegraphics[width=\columnwidth]{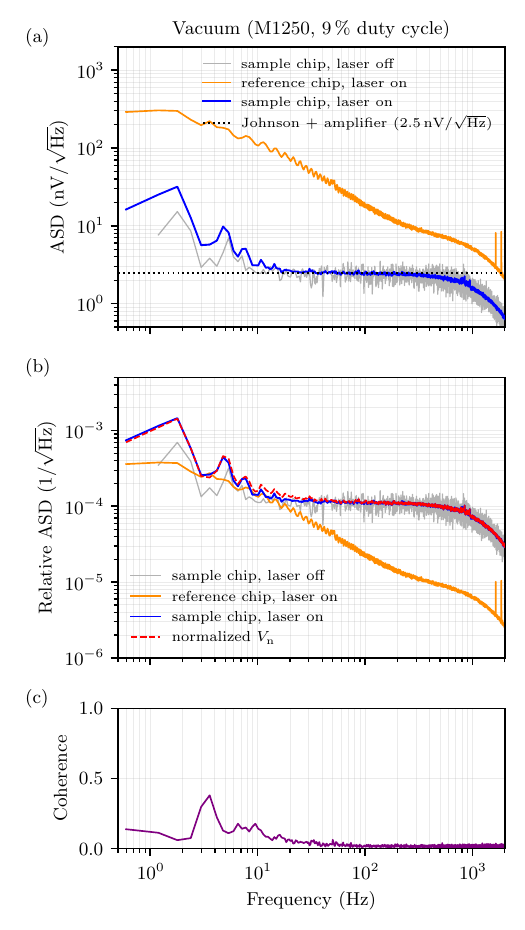}
    \caption{Noise of the balanced EC-QCL measurement for the M1250 chip at a duty cycle of \SI{9}{\percent} in vacuum. (a) Input-referred residual amplitude spectral density of the sample and the reference chip with the laser on and of the sample chip with the laser off. The dotted line marks the calculated Johnson and amplifier noise of \SI{2.5}{\nano\volt/\sqrt{\hertz}}. (b) Relative noise: residual amplitude spectral density divided by the photothermal step amplitude of the respective chip for the sample chip ($\Delta V_\mathrm{S}$) and the reference chip ($\Delta V_\mathrm{R}$) with the laser on, and for the normalized signal $V_\mathrm{n}=\Delta V_\mathrm{S}/\Delta V_\mathrm{R}$. The laser-off curve is the noise of the sample chip without illumination, divided by the same step amplitude as its laser-on curve; it marks the detector noise floor relative to the signal. Noise common to both chips cancels in $V_\mathrm{n}$, whereas uncorrelated noise adds in quadrature, so that the distance between the curves of $\Delta V_\mathrm{S}$ and $V_\mathrm{n}$ shows the effect of the normalization. (c) Magnitude-squared coherence between the residuals of the sample and the reference chip.}
    \label{fig:illum}
\end{figure}

The disturbances removed in Sec.~\ref{sec:norm} are spectral structure that repeats from scan to scan. We now turn to the random noise in time, which a balanced scheme also cancels if it originates from the intensity of the laser. We analyze the residual noise of repeated scans, that is, the scan-to-scan fluctuations that remain after the mean photothermal response at each step is subtracted (Supplemental Material, Sec.~S8). Figure~\ref{fig:illum} shows the result for the M1250 chip at a duty cycle of \SI{9}{\percent} in vacuum.

Above about \SI{20}{\hertz}, the noise of the sample chip is white at \SI{2.3}{\nano\volt/\sqrt{\hertz}}, equal to its laser-off level and in agreement with the calculated Johnson and amplifier noise. Below a few hertz, where the spectral points are acquired, the sample chip shows additional noise under illumination. Averaged between 0.5 and \SI{3}{\hertz}, it is about \SI{19}{\nano\volt/\sqrt{\hertz}}, with a maximum of \SI{32}{\nano\volt/\sqrt{\hertz}} near \SI{1.8}{\hertz}. It is about two times the laser-off level between \SI{1}{\hertz} and \SI{3}{\hertz} and includes sidebands at harmonics of the switching frequency. The reference chip has a lower relative noise level.

This additional noise is largely uncorrelated with the reference signal. The magnitude-squared coherence between the two chips is mostly below 0.3, except at an interference line of the setup at \SI{3.6}{\hertz}. Consequently, the normalization reduces the noise of the sample signal by only \SI{5}{\percent} to \SI{20}{\percent} below \SI{2}{\hertz}. Intensity noise of the EC-QCL would be common to both chips, so it is not the main source. Possible contributions are beam-pointing fluctuations and fluctuations of the sample response; we cannot distinguish between them with the present data. At atmospheric pressure, the noise of the sample chip remains at its laser-off level.

The balanced scheme thus suppresses the disturbances that are common to both chips, which dominate the spectral roughness (Table~\ref{tab:spec}), together with slow power drifts between scans. It does not reduce this uncorrelated low-frequency noise, which sets the repeat noise in vacuum. The consequences for the LoD are quantified next.

\subsection{Limit of detection and peak repeatability}\label{sec:lod}

\begin{figure}
    \centering
    \includegraphics[width=\columnwidth]{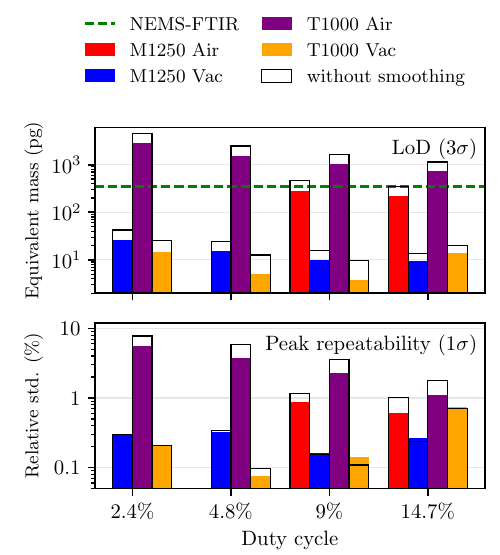}
    \caption{Limit of detection ($3\sigma$, equivalent mass of PS) and peak repeatability ($1\sigma$) for both chips in vacuum and at atmospheric pressure as a function of the EC-QCL duty cycle, measured with the balanced scheme. Filled bars: after Savitzky-Golay smoothing (9 points, second order); open bars: without smoothing. Dashed line: NEMS-FTIR in vacuum, also after spectral smoothing \cite{timarac2026picogram}.}
    \label{fig:lod}
\end{figure}

We determined the LoD from ten repeated spectra of the PS band at \SI{1493}{\wn} for EC-QCL duty cycles of 2.4, 4.8, 9, and \SI{14.7}{\percent} (Appendix~\ref{app:spec}; all spectra are shown in the Supplemental Material, Sec.~S7). Figure~\ref{fig:lod} summarizes the results.

In vacuum, the LoD of the M1250 chip decreases with the optical power from \SI{26.5}{\pico\gram} at \SI{2.4}{\percent} to \SI{9.3}{\pico\gram} at \SI{14.7}{\percent} duty cycle. The T1000 chip reaches lower values up to \SI{9}{\percent}, consistent with its higher responsivity in vacuum, with a minimum of \SI{3.8}{\pico\gram} at \SI{9}{\percent}. At \SI{14.7}{\percent}, its LoD increases again to \SI{13.7}{\pico\gram}. At this power, the reference chip adds noise: its light-induced noise between \SI{30}{\hertz} and \SI{100}{\hertz} reaches about 40 times its laser-off level. The T1000 chip is also slower, and its on and off times in vacuum had to be extended from \SI{0.3}{\second} to \SI{1}{\second}, which makes it more susceptible to low-frequency noise and drift.

At atmospheric pressure, the lowest LoD is \SI{215}{\pico\gram}, obtained with the M1250 chip at \SI{14.7}{\percent}. For this chip, the LoD at atmospheric pressure is 23 to 29 times higher than in vacuum at the same duty cycle. The step amplitude of the sample chip is about 31 times smaller than in vacuum, while its noise remains at the laser-off level. The higher LoD is therefore explained by the lower responsivity due to gas-mediated heat loss, without additional noise. For the T1000 chip, the step amplitude is about 117 times smaller than in vacuum. These ratios are smaller than the responsivity ratios of Table~\ref{tab:resp}, which were measured with a focused beam, but they show the same ordering: the trampoline is the more sensitive chip in vacuum, and the membrane at atmospheric pressure. Without spectral smoothing, the lowest LoDs are \SI{9.6}{\pico\gram} in vacuum and \SI{353}{\pico\gram} at atmospheric pressure.

The reference normalization affects repeatability and LoD differently. For the M1250 chip in vacuum, the step amplitudes of the sample and the reference chip are strongly correlated from scan to scan (correlation coefficient of at least 0.99 at duty cycles up to \SI{9}{\percent}). Slow power drifts of the laser then dominate the scan-to-scan variation, and the normalization improves the peak repeatability by a factor of 1.8 to 3.2 compared with the uncorrected sample signal. At atmospheric pressure, the scan-to-scan variation of the sample signal is not caused by the laser, and the repeatability does not improve. The repeat-scan LoD of Fig.~\ref{fig:lod} is not lowered by the normalization. For the M1250 chip, evaluated on the uncorrected sample signal, it would be 1.4 to 1.8 times lower, because the laser power at the PS band is higher than in the baseline region and because the division amplifies the noise at the water-vapor lines. This metric, however, does not see the water-vapor lines and the power envelope, which repeat from scan to scan and limit the identification of a band in a single spectrum. These are captured by the spectral roughness of Table~\ref{tab:spec}, which the normalization reduces by a factor of 1.5 to 3.4. All LoDs in Fig.~\ref{fig:lod} refer to the normalized spectra.

In terms of the LoD, the comparison with nanomechanical detection reverses relative to the FTIR spectra of Fig.~\ref{fig:spec_ftir}. The lowest LoD of the balanced thermoresistive scheme in vacuum, \SI{3.8}{\pico\gram}, is about 90 times lower than the \SI{351}{\pico\gram} reported for NEMS-FTIR \cite{timarac2026picogram}, and the \SI{215}{\pico\gram} obtained at atmospheric pressure is still below the NEMS-FTIR value in vacuum. Both values are obtained after spectral smoothing. This comparison is between two instruments, each with its light source, and it does not reflect the detectors: the M1250 membrane has a 20 times higher NEP than the nanomechanical membrane. The gain comes from the optical power of the EC-QCL, which a nanomechanical resonator cannot fully use because of stress relaxation and its nonlinear response.

\section{Conclusion and outlook}

We have shown photothermal IR spectroscopy with thermoresistive SiN membranes and trampolines in a balanced EC-QCL scheme. The chips act as sample carrier and detector and are read out as a Wheatstone bridge without frequency tracking. Their sensitivity is limited by the $1/f$ noise of the Au resistors, with an NEP of \SI{400}{\pico\watt/\sqrt{\hertz}} for the membrane and about \SI{250}{\pico\watt/\sqrt{\hertz}} for the trampoline in vacuum. At atmospheric pressure, heat conduction through the gas reduces the responsivity by about two orders of magnitude, and the membrane becomes the more sensitive design.

A Pt-coated reference chip, illuminated by one half of the same beam inside the chamber, suppresses the disturbances that are common to both chips. It largely removes the power envelope of the EC-QCL and the water-vapor lines of the beam path, which reduces the spectral roughness within a single spectrum by a factor of 1.5 to 3.4, and it corrects slow power drifts, which improves the peak repeatability of the M1250 chip in vacuum by up to a factor of 3.2. The remaining low-frequency noise of the sample signal under illumination is largely uncorrelated between the two chips and is not reduced; its origin remains to be identified. Identifying and removing this noise is the most direct route to a lower LoD in vacuum. At atmospheric pressure, the noise is at the detector limit, so that resistors with lower $1/f$ noise or a higher temperature coefficient of resistance would improve the sensitivity.

For PS nanoparticles, the LoD is \SI{3.8}{\pico\gram} in vacuum and \SI{215}{\pico\gram} at atmospheric pressure, compared with \SI{351}{\pico\gram} for NEMS-FTIR in vacuum. The present work demonstrates static measurements of deposited analytes. Operation at atmospheric pressure makes the platform compatible with future time-resolved studies of semi-volatile compounds and of adsorption and desorption processes, which are not accessible in vacuum.

The LoD reported here is derived from the noise of repeated spectra of a single deposited mass. In future work, we plan to record a full calibration curve with several deposited masses of the analyte and to determine the method LoD, which also includes the variation of the sample preparation and deposition from chip to chip. We further plan to identify the cause of the incomplete cancellation of the water-vapor lines in the normalized spectra, with the pointing stability of the EC-QCL and the linearity of the reference chip as the main candidates.

\begin{acknowledgments}
This project received funding from the European Innovation Council under the European Union's Horizon Europe Transition Open program (grant agreement 101058711-NEMILIES) and from the Novo Nordisk Foundation under the project MASMONADE (Project No. NNF22OC0077964).
\end{acknowledgments}

\appendix

\section{Readout and responsivity measurement}\label{app:readout}

The bridge is driven with a \SI{100}{\kilo\hertz} sinusoidal voltage from a lock-in amplifier. The differential bridge voltage is amplified with an instrumentation amplifier (INA849, gain $G=182$, input-referred noise $S_\mathrm{amp}=\SI{2.25e-18}{\volt\squared/\hertz}$ according to the datasheet) and demodulated with the lock-in amplifier. A Zurich Instruments MFLI is used for the responsivity and FTIR measurements. For the balanced EC-QCL measurements, the two chips are read out with two INA849 amplifiers and the internal lock-in amplifiers of two synchronized PHILL devices (Invisible-Light Labs GmbH). The chamber is evacuated with a turbo pump system (Agilent TPS-mini).

The responsivity is measured with the laser of a laser Doppler vibrometer (MSA-500, Polytec GmbH) at \SI{633}{\nano\meter} with an optical power of approximately \SI{270}{\micro\watt}. The beam is focused onto the center of the chip with a beam waist of about \SI{58}{\micro\meter} and positioned with the integrated microscope.

The nanomechanical resonator used for comparison is driven and read out with the PHILL frequency-tracking system (Invisible-Light Labs GmbH).

\section{Finite element simulations}\label{app:fem}

The FEM simulations were performed with COMSOL Multiphysics. The suspended structure with its electrodes is modeled, and the boundaries at the frame are set to $T_0=\SI{293.15}{\kelvin}$. A Gaussian beam with power $P_0$ and a beam waist of \SI{58}{\micro\meter} illuminates the center, and the absorbed power is $P_\mathrm{a}=\alpha_\mathrm{perf}\alpha_\mathrm{SiN}P_0$, where $\alpha_\mathrm{perf}=0.6$ accounts for the perforation. The thermal conductivities are \SI{1.65}{\watt\per\meter\per\kelvin} for SiN and \SI{318}{\watt\per\meter\per\kelvin} for Au \cite{bai2009thermal,mason2020violation}. The static responsivity is obtained from the average temperature increase of the electrodes. For atmospheric pressure, air domains above and below the structure are included. The meshing strategy, a convergence study, and temperature and heat-flux distributions are given in the Supplemental Material, Sec.~S2.

\section{Spectroscopy}\label{app:spec}

\textit{Sampling.} A volume of \SI{10}{\nano\liter} of a PS nanoparticle dispersion with a concentration of \SI{1000}{\micro\gram/\milli\liter} is deposited onto the perforated area with a piezoelectric nanodroplet dispenser, following the protocol of Ref.~\cite{timarac2026picogram}. This corresponds to a PS mass of \SI{10}{\nano\gram} (Supplemental Material, Sec.~S6).

\textit{EC-QCL spectroscopy.} The EC-QCL (MIRcat, Daylight Solutions) is operated at a pulse rate of \SI{150}{\kilo\hertz}. The D-shaped mirror is a Thorlabs PFD10-03-M02. For the full spectra of Figs.~\ref{fig:raw} and \ref{fig:spec_qcl}, the duty cycle is \SI{14.7}{\percent} (\SI{9}{\percent} for the T1000 chip in vacuum), the step size is \SI{1}{\wn}, and the laser is on for \SI{0.30}{\second} and off for \SI{0.33}{\second} at each wavenumber (\SI{0.50}{\second} and \SI{0.53}{\second} for the T1000 chip in vacuum). For the LoD, ten spectra are recorded per configuration from \SI{1550}{\wn} (M1250) or \SI{1540}{\wn} (T1000) toward lower wavenumbers in steps of \SI{0.7}{\wn}, with \SI{0.30}{\second} on and \SI{0.33}{\second} off (\SI{1.00}{\second} and \SI{1.03}{\second} for the T1000 chip in vacuum). For the M1250 chip at atmospheric pressure, only the duty cycles of \SI{9}{\percent} and \SI{14.7}{\percent} are used. At least nine of the ten spectra are used for each configuration.

\textit{Data processing.} The bridge signals of both chips are processed identically. Each signal is low-pass filtered with a fourth-order Bessel filter with a cutoff frequency of \SI{7}{\hertz}, applied forward and backward. The step amplitude is evaluated at both the switch-on and the switch-off edge, and the spectrum is obtained from Eq.~(\ref{eq:ratio}). For the LoD, each spectrum is smoothed with a Savitzky-Golay filter (9 points, second order), which reduces white noise by a factor of about 0.5 and the PS peak height by less than \SI{4}{\percent}, and a first-order baseline fitted outside 1480 to \SI{1510}{\wn} is subtracted. The baseline noise $\sigma_\mathrm{baseline}$ is the root mean square, over the region from 1520 to \SI{1540}{\wn}, of the standard deviation across the repeated spectra. For the full spectra, a 7-point second-order Savitzky-Golay filter and a fourth-order baseline fitted outside the PS bands are used. The spectral roughness $\rho_\mathrm{spec}$ [Eq.~(\ref{eq:rough})] is evaluated on these single spectra between 1520 and \SI{1540}{\wn} without smoothing, for the uncorrected sample signal $\Delta V_\mathrm{S}$ and for the normalized signal $V_\mathrm{n}$, each after subtracting a fourth-order baseline fitted outside 1430 to 1465, 1480 to 1510, and 1550 to \SI{1620}{\wn}. All settings are given in the Supplemental Material, Sec.~S5.

\textit{FTIR spectroscopy.} The chip replaces the internal detector of the spectrometer (Vertex 70, Bruker Optics) and is operated in vacuum at approximately \SI{e-5}{\milli\bar} with $V_\mathrm{d}=\SI{100}{\milli\volt}$. The spectra are recorded in step-scan mode with a stabilization delay of \SI{300}{\milli\second} within 5 minutes, and the spectrum of a blank chip is subtracted (Supplemental Material, Sec.~S4).

\bibliography{bibliography}

\end{document}


\title{Supplemental Material: Balanced photothermal infrared spectroscopy with thermoresistive silicon nitride membranes}
\author{Hajrudin Be\v{s}i\'{c}}
\author{Jelena Timarac-Popovi\'{c}}
\author{Kostas Kanellopulos}
\author{Silvan Schmid}
\affiliation{Institute of Sensor and Actuator Systems, TU Wien, Gusshausstrasse 27-29, 1040 Vienna, Austria}
\maketitle

\section{Thermal equivalent circuit model}\label{sec:thermal}
Figure~2(c) of the main text illustrates the thermal equivalent circuit model of the thermoresistive chips (similar to \cite{Besic2024Optimized}), where the middle perforated area is heated by the light power fraction that gets absorbed by the sample. The heating of the sample is represented by a power source generating heat at a rate of \( P_\mathrm{a} \). The absorbed power transfers through the thermal resistance of the middle perforated area given by \cite{Kanellopulos2025}
\begin{equation}
    \mathcal{R}_\mathrm{perf} = (4 \pi k_\mathrm{c} d)^{-1},
\end{equation}
where \( k_\mathrm{c} \) is the thermal conductivity and $d$ is the membrane thickness. In our calculations we use $k_c = 1.65~\mathrm{W\,m^{-1}\,K^{-1}}$ for SiN and $k_c = 318~\mathrm{W\,m^{-1}\,K^{-1}}$ for gold at room temperature, consistent with \cite{bai2009thermal, mason2020violation}. 

Additional heat dissipation occurs due to radiative heat transfer. This radiative transfer is described by the Stefan-Boltzmann law \cite{silvanbook2nd, piller2020thermal}:
\begin{equation}
    q_\mathrm{rad} = 2 \eta A_\mathrm{perf} \sigma_\mathrm{SB} \left[ (\Delta T_\mathrm{perf} + T_0)^4 - T_0^4 \right],
\end{equation}
where \( \eta \) is the emissivity of the surface, \( A_\mathrm{perf} \) the perforated surface area, $\sigma_{SB}$ the Stefan-Boltzmann constant, \( T_0 \) the ambient temperature, and \( \Delta T_\mathrm{perf} \) the temperature change of the perforated area.
For small variations in temperature (\( \Delta T_\mathrm{perf} \)), the radiative heat exchange can be approximated by linearizing the Stefan-Boltzmann law around the ambient temperature. This yields an effective thermal resistance to the surroundings:
\begin{equation}
    \mathcal{R}_\mathrm{rad} = \frac{\Delta T_\mathrm{perf}}{q_\mathrm{rad}} = \frac{1}{8 \eta A_\mathrm{perf} \sigma_\mathrm{SB} T_0^3}.
    \label{eq:theta_rad}
\end{equation}

If the chip operates at atmospheric pressure, additional heat loss occurs due to convection and gaseous conduction:
\begin{equation}
    q_\mathrm{gas} = h_\mathrm{gas} A_\mathrm{perf} \Delta T_\mathrm{perf} =  \frac{\Delta T_\mathrm{perf}}{\mathcal{R}_\mathrm{gas}},
    \label{eq:r_conv}
\end{equation}
where \( h_\mathrm{gas} \) is the gas-mediated heat transfer coefficient and \( \mathcal{R}_\mathrm{gas} = \mathcal{R}_\mathrm{gas,conv} \parallel \mathcal{R}_\mathrm{gas,cond}\) is the corresponding thermal resistance of the parallel paths through convection and gas conduction.
In a general formulation, the coefficient $h_\mathrm{gas}$ can be expressed as \cite{bergman2011fundamentals}
\begin{equation}\label{eq:h_conv_general}
    h_\mathrm{gas} = \frac{k_\mathrm{c}^\mathrm{gas}(T)}{L_\mathrm{c}} Nu(Ra(L_\mathrm{c},T)),
\end{equation}
where $L_\mathrm{c}$ is the characteristic convection length, $k_\mathrm{c}^\mathrm{gas}(T)$ is the gas thermal conductivity, $Nu$ is the Nusselt correlation number, and $Ra$ is the Rayleigh number; the latter three quantities generally depend on the gas temperature $T$. As a rule of thumb, for $Ra\geq10^3-10^4$ buoyancy forces dominate and natural convection develops ($\mathcal{R}_\mathrm{gas,conv}\ll \mathcal{R}_\mathrm{gas,cond}$), leading to $Nu\gg1$ \cite{bergman2011fundamentals}. For $Ra<10^3$, buoyancy-driven motion is suppressed and gaseous conduction dominates ($\mathcal{R}_\mathrm{gas,conv}\gg \mathcal{R}_\mathrm{gas,cond}$). In this regime, the Nusselt number approaches the diffusion limit, $Nu\rightarrow1$ \cite{eriksson1997thermal}. For the membrane and trampoline geometries investigated in this work, the calculated Rayleigh numbers remain in the range \(Ra\sim10^{-3}-10^{1}\), while the corresponding Nusselt numbers satisfy \(Nu=1\), indicating that heat transfer through air is dominated by gaseous conduction rather than buoyancy-driven natural convection.

In the case of the membrane, the heat flows through the electrodes and the SiN membrane into the chip frame. This process is characterized by the electrode thermal resistance \( \mathcal{R}_\mathrm{el} \) and the membrane thermal resistance \( \mathcal{R}_\mathrm{m} \). The electrode and membrane thermal resistances are determined by three components: heat conduction, radiative heat transfer, and gas conduction heat transfer. Thus, the total electrode and membrane thermal resistances are given by:
\begin{equation}
\begin{aligned}
    \frac{1}{\mathcal{R}_\mathrm{el}} &= \frac{1}{\mathcal{R}_\mathrm{el,cond}} + \frac{1}{\mathcal{R}_\mathrm{el,rad}} + \frac{1}{\mathcal{R}_\mathrm{el,gas}},\\
    \frac{1}{\mathcal{R}_\mathrm{m}} &= \frac{1}{\mathcal{R}_\mathrm{m,cond}} + \frac{1}{\mathcal{R}_\mathrm{m,rad}} + \frac{1}{\mathcal{R}_\mathrm{m,gas}},
\end{aligned}
\end{equation}
where \( \mathcal{R}_\mathrm{m,cond}/\mathcal{R}_\mathrm{el,cond} \) represents the conduction component, \( \mathcal{R}_\mathrm{m,rad}/\mathcal{R}_\mathrm{el,rad} \) represents the radiative component, and \( \mathcal{R}_\mathrm{m,gas}/\mathcal{R}_\mathrm{el,gas} \) represents the  component of the heat transfer through the surrounding gas.
The gas-mediated heat transfer resistances are obtained from the relation in equation~\eqref{eq:r_conv}, replacing $A_\mathrm{perf}$ with the effective electrode and membrane areas $A_\mathrm{el}$ and $A_\mathrm{m}$, respectively. This approximation applies under atmospheric conditions, whereas gas heat transfer becomes negligible ($\mathcal{R}_\mathrm{gas} \rightarrow \infty$) in vacuum.
These parameters have a dependency on the size of the membrane and are given by \cite{Kanellopulos2025, kurek2017nanomechanical}:
\begin{equation}
\begin{aligned}
    \mathcal{R}_\mathrm{el,cond} &\propto L, \\
    \mathcal{R}_\mathrm{el,rad} &\propto 1/L, \\
    \mathcal{R}_\mathrm{el,gas} &\propto 1/L, \\
    \mathcal{R}_\mathrm{m,cond} &\propto \ln{\left( \frac{2L}{\sqrt{\pi}w_\mathrm{perf}} \right)}, \\
    \mathcal{R}_\mathrm{m,rad}  &\propto 1/L^2, \\
    \mathcal{R}_\mathrm{m,gas} &\propto 1/L^2.
    \label{eq:membrane_comp}
\end{aligned}
\end{equation}

To maximize the temperature increase in the electrodes (\( \Delta T_\mathrm{el} \)), \( \mathcal{R}_\mathrm{rad} \), \( \mathcal{R}_\mathrm{gas} \), $\mathcal{R}_\mathrm{el}$ and \( \mathcal{R}_\mathrm{m} \) should be as high as possible. Due to the lower specific thermal resistance of gold compared to the SiN membrane, the electrodes act as a cooling element on the membrane. By designing circular electrodes that encapsulate the sampling area $A_\mathrm{perf}$ and minimizing its dimensions, the membrane region experiencing the temperature difference $\Delta T_\mathrm{perf}$ is reduced, thereby limiting radiative and gas-mediated losses.

The resulting temperature change in the electrodes is given by:
\begin{equation}
    \Delta T_\mathrm{el} \cong q_\mathrm{el} \mathcal{R}_\mathrm{el},
\end{equation}
where \( q_\mathrm{el} = \kappa P_\mathrm{a} \) is the heat flux through the electrodes. By applying Kirchhoff's laws, specifically the current divider rule, to the thermal equivalent circuit, the parameter \( \kappa \) can be expressed as:
\begin{equation}
    \kappa = 
    \frac{\mathcal{R}_\mathrm{gas} \parallel \mathcal{R}_\mathrm{rad}}
         {\mathcal{R}_\mathrm{gas} \parallel \mathcal{R}_\mathrm{rad} + \mathcal{R}_\mathrm{perf} + \mathcal{R}_\mathrm{el} \parallel \mathcal{R}_\mathrm{m}} 
    \cdot 
    \frac{\mathcal{R}_\mathrm{m}}{\mathcal{R}_\mathrm{el} + \mathcal{R}_\mathrm{m}},
\end{equation}
where \( \parallel \) denotes a parallel connection between thermal resistances.

Inserting $\kappa$ and combining the resistances into $\mathcal{R}_\mathrm{loss}=\mathcal{R}_\mathrm{rad}\parallel\mathcal{R}_\mathrm{gas}$, for the losses of the heated area to the surroundings, and $\mathcal{R}_\mathrm{frame}=\mathcal{R}_\mathrm{el}\parallel\mathcal{R}_\mathrm{m}$, for the path to the frame, gives Eq.~(2) of the main text,
\begin{equation}
    \Delta T_\mathrm{el} = \kappa P_\mathrm{a}\mathcal{R}_\mathrm{el}
    = P_\mathrm{a}\,\frac{\mathcal{R}_\mathrm{loss}\,\mathcal{R}_\mathrm{frame}}{\mathcal{R}_\mathrm{loss}+\mathcal{R}_\mathrm{perf}+\mathcal{R}_\mathrm{frame}}.
    \label{eq:dTel_short}
\end{equation}
The fraction in Eq.~\eqref{eq:dTel_short} is the effective thermal resistance $\beta\mathcal{R}$ that enters the static responsivity in the main text. If the losses to the surroundings are negligible ($\mathcal{R}_\mathrm{loss}\gg\mathcal{R}_\mathrm{perf}+\mathcal{R}_\mathrm{frame}$), it reduces to $\mathcal{R}_\mathrm{frame}$. If they dominate ($\mathcal{R}_\mathrm{loss}\ll\mathcal{R}_\mathrm{perf}+\mathcal{R}_\mathrm{frame}$), it reduces to $\mathcal{R}_\mathrm{loss}\mathcal{R}_\mathrm{frame}/(\mathcal{R}_\mathrm{perf}+\mathcal{R}_\mathrm{frame})$. Note that $\mathcal{R}_\mathrm{el}$ and $\mathcal{R}_\mathrm{m}$ themselves contain radiative and gas-mediated contributions, so that $\mathcal{R}_\mathrm{frame}$ also depends on the pressure.

To achieve a higher temperature increase (\( \Delta T_\mathrm{el} \)), the thermal resistance of the electrodes (\( \mathcal{R}_\mathrm{el} \)) and the membrane outside the electrodes (\( \mathcal{R}_\mathrm{m} \)) need to be maximized.  The temperature difference \( \Delta T_\mathrm{el} \) increases only gradually because the electrode conductive resistance \( \mathcal{R}_\mathrm{el} \) increases linearly and membrane resistance \( \mathcal{R}_\mathrm{m} \) scales logarithmically with membrane size in the conductive regime~\cite{Kanellopulos2025}, as expressed in equation~\eqref{eq:membrane_comp}. Beyond a certain characteristic length, however, radiative and gas-mediated losses, which scale inversely with the membrane size for the electrodes and square of the membrane size for the membrane, become dominant and reduce \( \mathcal{R}_\mathrm{el}/\mathcal{R}_\mathrm{m} \). Consequently, the membrane exhibits an optimal size at which the combined resistance \( \mathcal{R}_\mathrm{el} \parallel \mathcal{R}_\mathrm{m} \) reaches its maximum.

The thermal model for the trampoline is similar, with the only difference being that the electrodes do not need to encapsulate the perforated area, as heat must flow through the tethers. The tethers act as one dimensional heat transport channels, which modifies the scaling dependencies in the model as described in~\cite{Kanellopulos2025}:
\begin{equation}
\begin{aligned}
    \mathcal{R}_\mathrm{el,cond} &\propto L, \\
    \mathcal{R}_\mathrm{el,rad} &\propto 1/L, \\
    \mathcal{R}_\mathrm{el,gas} &\propto 1/L, \\
    \mathcal{R}_\mathrm{m,cond} &\propto L, \\
    \mathcal{R}_\mathrm{m,rad}  &\propto 1/L, \\
    \mathcal{R}_\mathrm{m,gas} &\propto 1/L.
    \label{eq:trampoline_comp}
\end{aligned}
\end{equation}
Similar to the membrane, the trampoline also exhibits an optimal size at which the combined resistance \( \mathcal{R}_\mathrm{el} \parallel \mathcal{R}_\mathrm{m} \) is maximized. However, this maximum occurs at a larger characteristic size, since radiative and gas-mediated losses scale linearly rather than inversely quadratically with trampoline dimensions.

\section{Finite element method simulations}\label{sec:fem}
\subsection{Mesh division strategy and convergence study}

\begin{figure*}[htbp]
    \centering
    \includegraphics[width=0.5\textwidth]{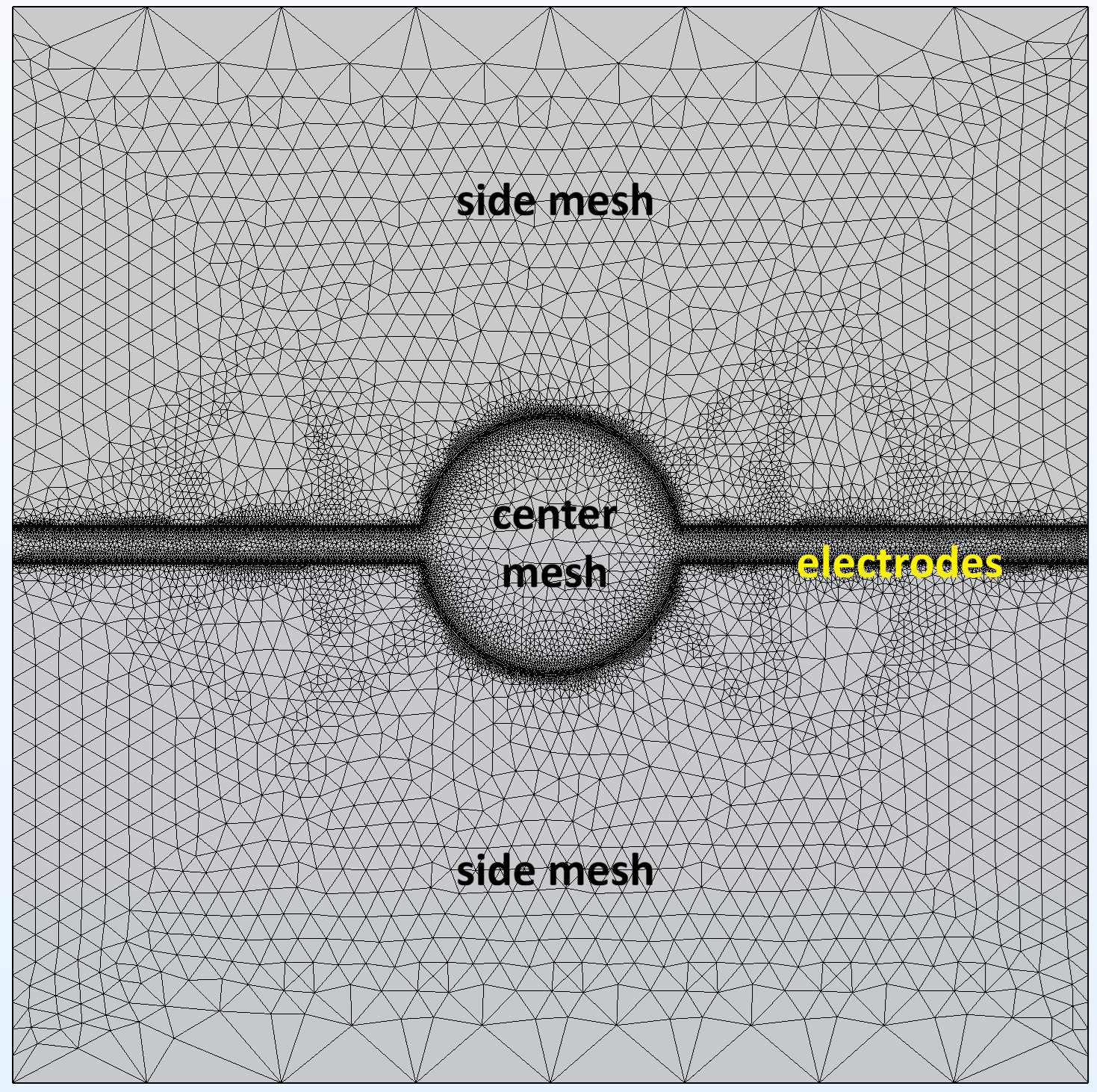}
    \caption{Representative FEM mesh for an M1250 membrane under vacuum conditions. The mesh is refined first in the electrode domains, followed by the central SiN region where the laser beam impinges (center mesh). The lateral SiN regions (side mesh) are meshed more coarsely, since weaker temperature gradients are expected away from the illuminated region.}
    \label{fig:mesh}
\end{figure*}

The FEM simulations were performed using a hierarchical mesh-refinement strategy, designed to accurately resolve the regions that most strongly affect the simulated responsivity. Since the responsivity is extracted from the average electrode temperature increase, \(\langle \Delta T_\mathrm{el}\rangle\), the electrode domains were meshed first and with the highest resolution. A tetrahedral mesh was used for the electrodes, with a minimum in-plane element size of \(50\,\mathrm{nm}\) and a maximum in-plane element size equal to the electrode width. A representative mesh for an M1250 membrane under vacuum conditions is shown in Fig.~\ref{fig:mesh}.

After meshing the electrodes, the SiN region between them, where the Gaussian laser beam is absorbed, was locally refined using a triangular mesh. This central region is expected to exhibit the largest temperature gradients and was therefore meshed with an element size chosen relative to the beam waist \(w_0\). The remaining lateral SiN regions were meshed more coarsely to reduce the computational cost while maintaining numerical accuracy. For ambient-pressure simulations, the surrounding air domains above and below the structures were meshed last, with a progressively coarser mesh away from the membrane surface.

Mesh convergence was evaluated by monitoring \(\langle \Delta T_\mathrm{el}\rangle\), which is the key FEM output used to calculate the simulated responsivity. The relative deviation for each mesh configuration was calculated with respect to the finest mesh as
\begin{equation}\label{eq:deviation}
    \delta_{\Delta T_\mathrm{el}, i} =
    \left|
    \frac{
    \langle\Delta T_\mathrm{el}\rangle_i -
    \langle\Delta T_\mathrm{el}\rangle_\mathrm{ref}
    }{
    \langle\Delta T_\mathrm{el}\rangle_\mathrm{ref}
    }
    \right|\times 100\%.
\end{equation}

\begin{figure}[htb]
    \centering
    \captionsetup[subfigure]{position=top,singlelinecheck=off,justification=raggedright}

    \subfloat[]{%
        \includegraphics[width=0.48\textwidth]{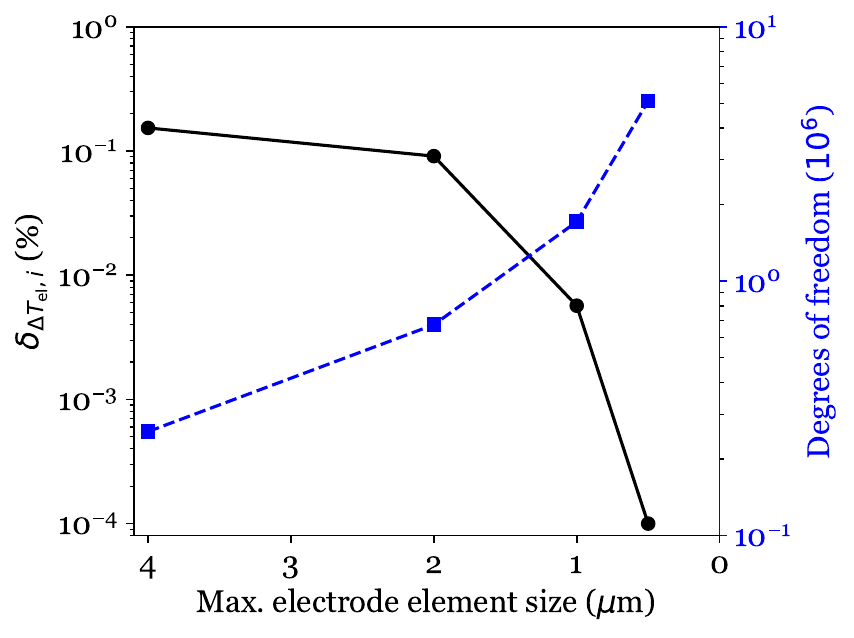}
        \label{fig:conv_el_max}
    }
    \hfill
    \subfloat[]{%
        \includegraphics[width=0.48\textwidth]{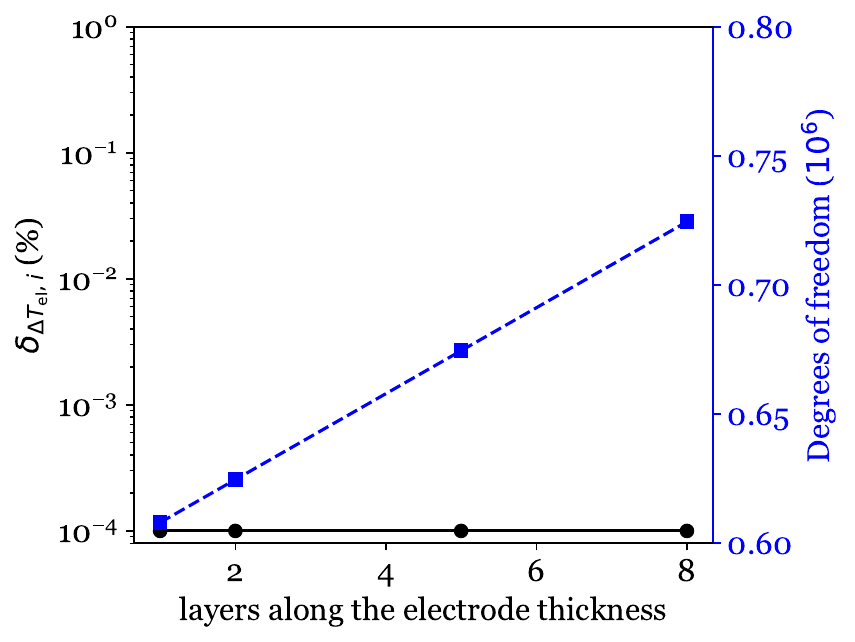}
        \label{fig:conv_el_thickness}
    }

    \vspace{0.4cm}

    \subfloat[]{%
        \includegraphics[width=0.48\textwidth]{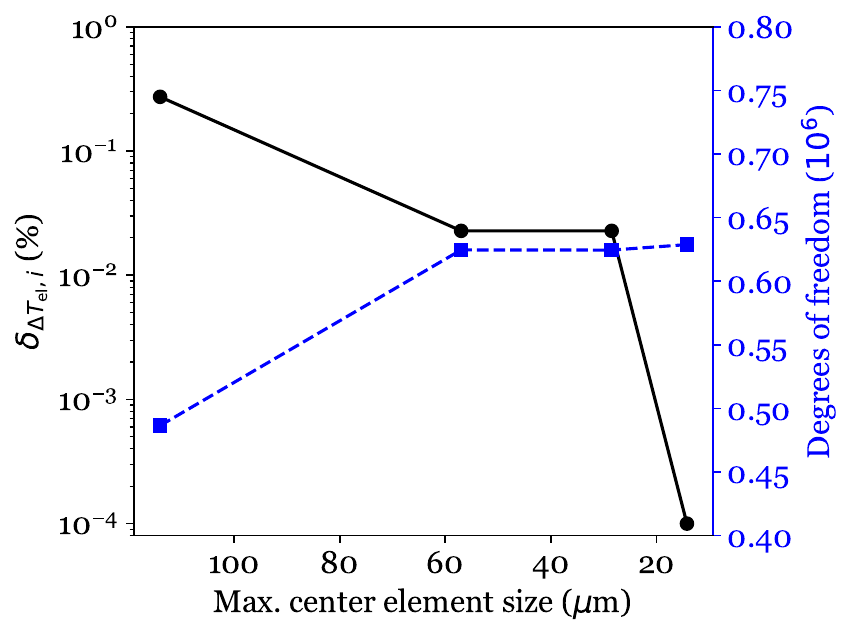}
        \label{fig:conv_center_max}
    }
    \hfill
    \subfloat[]{%
        \includegraphics[width=0.48\textwidth]{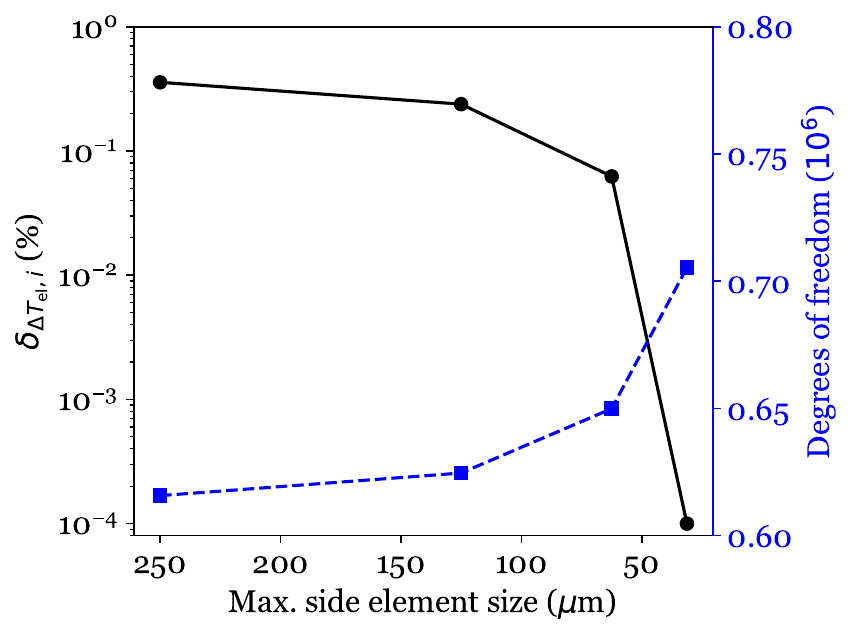}
        \label{fig:conv_side_max}
    }

    \caption{Mesh-convergence analysis for a representative M1250 membrane simulated under vacuum conditions with \(P_0=75~\mathrm{mW}\). The relative deviation in the average electrode temperature increase, \(\delta_{\Delta T_\mathrm{el},i}\), is shown together with the corresponding number of degrees of freedom for four mesh-refinement parameters: (a) maximum in-plane element size of the electrodes, (b) number of elements along the electrode thickness, (c) maximum in-plane element size of the illuminated central SiN region, and (d) maximum in-plane element size of the lateral SiN regions.}
    \label{fig:convergence}
\end{figure}

A representative convergence analysis is shown in Fig.~\ref{fig:convergence} for an M1250 membrane simulated under vacuum conditions with \(P_0=75~\mathrm{mW}\). Four mesh parameters were independently varied: (i) the maximum in-plane element size of the electrodes, (ii) the number of elements along the electrode thickness, (iii) the maximum in-plane element size of the illuminated central SiN region, and (iv) the maximum in-plane element size of the lateral SiN regions. For each sweep, the black curve reports the relative deviation in \(\langle \Delta T_\mathrm{el}\rangle\), while the blue curve reports the corresponding number of degrees of freedom. For clarity in the semilogarithmic representation, the reference point, for which \(\delta_{\Delta T_\mathrm{el},\mathrm{ref}}=0\), is plotted at \(10^{-4}\%\).

The convergence study shows that \(\delta_{\Delta T_\mathrm{el}}\) remains below \(1\%\) for all investigated mesh parameters, including the least dense meshes. The maximum in-plane electrode element size was first varied, as shown in Fig.~\ref{fig:conv_el_max}. A value of \(2~\mu\mathrm{m}\), corresponding to the electrode width, was selected, since it already provides \(\delta_{\Delta T_\mathrm{el}}\leq 0.1\%\) while keeping the number of degrees of freedom below \(10^6\). The number of elements along the electrode thickness was then tested (Fig.~\ref{fig:conv_el_thickness}) and found to have negligible influence on \(\langle \Delta T_\mathrm{el}\rangle\); five layers were therefore used in the final simulations. 

The mesh size in the illuminated central SiN region was evaluated next, as reported in Fig.~\ref{fig:conv_center_max}. A maximum element size of \(57~\mu\mathrm{m}\), close to the beam waist \(w_0=58~\mu\mathrm{m}\), was selected, as further refinement produced only negligible changes in \(\langle \Delta T_\mathrm{el}\rangle\). Finally, the lateral SiN regions showed rapid convergence with mesh refinement (Fig.~\ref{fig:conv_side_max}); a maximum element size of \(125~\mu\mathrm{m}\) was therefore adopted. These mesh settings were used consistently for the FEM simulations reported in the main text.

\subsection{Temperature and heat-flux distribution}
\begin{figure}
    \centering
    \captionsetup[subfigure]{position=top,singlelinecheck=off,justification=raggedright}

    \subfloat[]{%
        \includegraphics[width=0.48\textwidth]{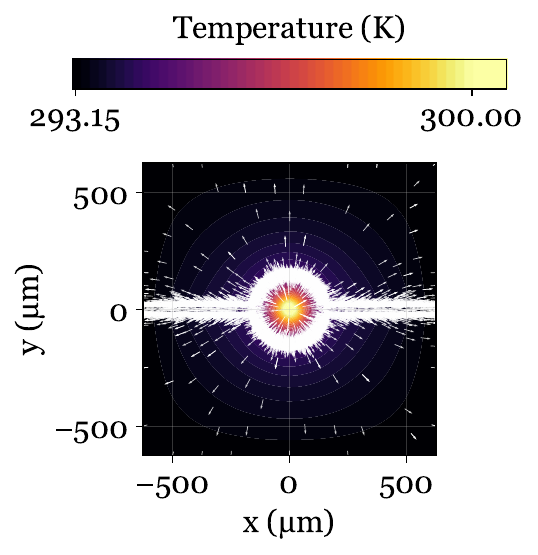}
        \label{fig:heatflux_mbrn}
    }
    \hfill
    \subfloat[]{%
        \includegraphics[width=0.48\textwidth]{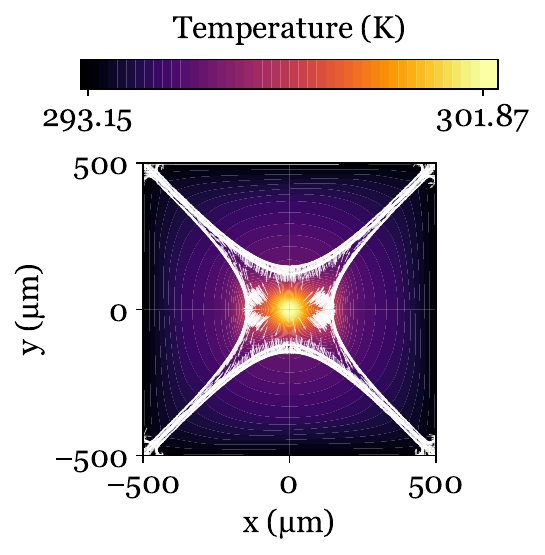}
        \label{fig:heatflux_trmp}
    }

    \caption{Representative FEM temperature and heat-flow distributions for (a) a M1250 membrane and (b) a T1000 trampoline sensor geometry in vacuum, for an input power of $P_0=3.3\ \mathrm{m W}$. The color maps show the temperature distribution on the device surface, while the arrows indicate the in-plane heat-flux direction and magnitude on a logarithmic scale. In both geometries, heat generated in the illuminated central region is preferentially guided through the metallic electrodes, which provide the lowest thermal-resistance pathway toward the frame.}
    \label{fig:heatflux}
\end{figure}

In addition to the mesh-convergence analysis, representative FEM output fields were extracted to visualize the temperature distribution and dominant heat-flow pathways in the simulated devices. Figure~\ref{fig:heatflux} shows the surface temperature distribution together with the in-plane heat-flux vector field for an M1250 membrane (Fig.~\ref{fig:heatflux_mbrn}) and a T1000 trampoline (Fig.~\ref{fig:heatflux_trmp}) under vacuum conditions. The color maps provide the spatial temperature distribution, including the temperature increase in the electrode domains, while the arrows indicate the direction and magnitude of the in-plane heat flux. Under these conditions, heat generated in the illuminated central region is mainly transported through the metallic electrodes, confirming that electrode-mediated thermal conduction is the dominant heat-dissipation pathway for both geometries.

\section{Voltage noise spectra for different drive voltages}\label{sec:asd}
\begin{figure}[htb]
    \centering
    \includegraphics[width=0.5\linewidth]{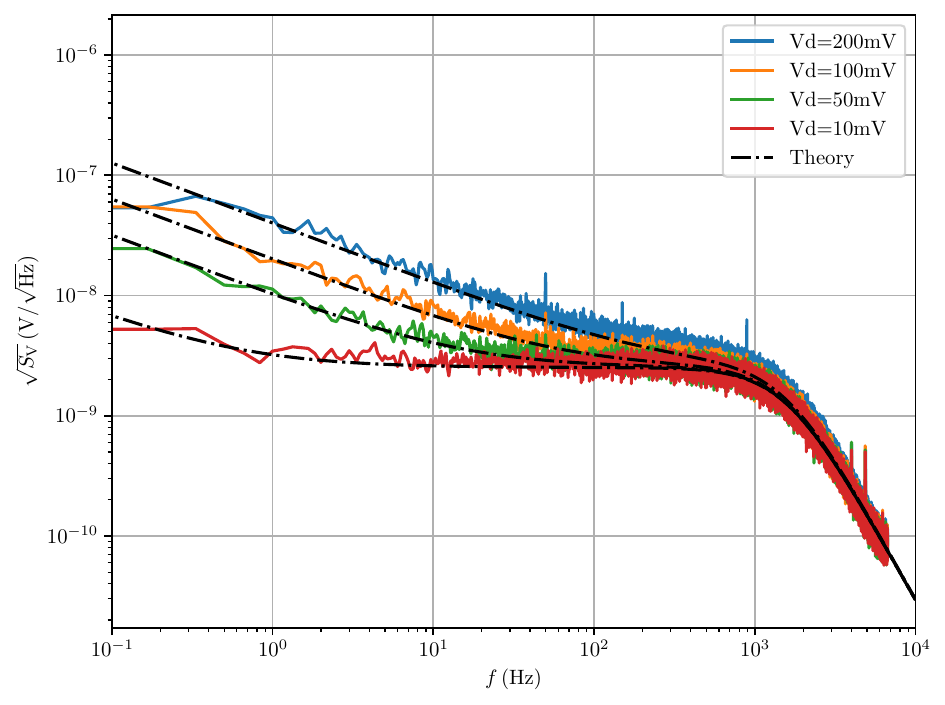}
    \caption{Amplitude spectral density (ASD) of the bridge voltage for a range of drive strengths, referred to the bridge input by dividing the measured spectra by the amplifier gain.}
    \label{fig:py_PSD_inV}
\end{figure}

The voltage ASDs are obtained by measuring the time-domain voltage for different drive strengths. For each signal the power spectral density (PSD) is calculated, and the ASD referred to the bridge is obtained by taking the square root of the PSD and dividing it by the amplifier gain. This yields the results shown in figure~\ref{fig:py_PSD_inV}.

\section{FTIR configuration}\label{sec:ftir}
\begin{figure}[htb]
    \centering
    \includegraphics[width=0.4\linewidth]{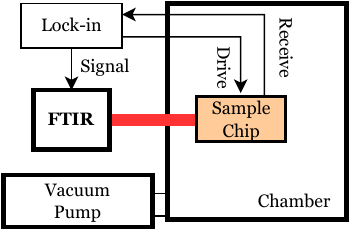}
    \caption{FTIR configuration. The chip replaces the internal detector of the FTIR spectrometer and is illuminated by its thermal source through the Michelson interferometer. The chip is read out as a Wheatstone bridge with an instrumentation amplifier and a lock-in amplifier.}
    \label{fig:ftir_setup}
\end{figure}

In the FTIR configuration (Fig.~\ref{fig:ftir_setup}), the chip replaces the internal detector of the spectrometer (Vertex 70, Bruker Optics). The radiation of the thermal source passes through the Michelson interferometer, the chip records the resulting interferogram, and the spectrum is obtained by Fourier transformation in the OPUS software of the spectrometer. The chip is read out with a Zurich Instruments MFLI lock-in amplifier. The chip is placed in a vacuum chamber at approximately $10^{-5}\,\mathrm{mbar}$ and driven with a voltage of $100\,\mathrm{mV}$. The measurement is performed using a step scan with a stabilization delay of $300\,\mathrm{ms}$ and lasts for 5 minutes. The measurements are conducted for both blank and sampled chips, and the blank spectrum is subtracted from the sampled spectrum to remove the background.

\section{EC-QCL acquisition and data processing}\label{sec:proc}
\subsection{Full spectra}
For the full spectra (Figs.~5 and 6(a) of the main text), the EC-QCL is operated at a duty cycle of 14.7\,\% (9\,\% for the T1000 chip in vacuum), corresponding to a $150\,\mathrm{kHz}$ pulse rate with a pulse width of $980\,\mathrm{ns}$ ($600\,\mathrm{ns}$). A step scan with steps of $1\,\mathrm{cm^{-1}}$ between $1400\,\mathrm{cm^{-1}}$ and $1700\,\mathrm{cm^{-1}}$ is performed, where the laser is turned on for $0.30\,\mathrm{s}$ and off for $0.33\,\mathrm{s}$ at each wavenumber ($0.50\,\mathrm{s}$ and $0.53\,\mathrm{s}$ for the T1000 chip in vacuum). The spectra are normalized by the reference chip signal as described below. A 7-point second-order Savitzky-Golay filter is used for the $1\,\mathrm{cm^{-1}}$ spacing, and a fourth-order baseline fitted outside the PS bands (1430 to 1465, 1480 to 1510 and 1550 to 1620~$\mathrm{cm^{-1}}$) is subtracted.

\subsection{Spectra for the limit of detection}
To determine the LoD of the thermoresistive chips in combination with the EC-QCL, M1250 and T1000 chips are loaded with 10~ng of polystyrene (PS), and 10 spectra are recorded with the balanced setup for each investigated EC-QCL duty cycle: 2.4, 4.8, 9 and 14.7\,\% for both chips in vacuum and for the T1000 chip at atmospheric pressure; for the M1250 chip at atmospheric pressure, only the duty cycles of 9\,\% and 14.7\,\% are used. The spectra are recorded from 1550~$\mathrm{cm^{-1}}$ (M1250) or 1540~$\mathrm{cm^{-1}}$ (T1000) towards lower wavenumbers in steps of 0.7~$\mathrm{cm^{-1}}$, covering the baseline region and the PS band at 1493~$\mathrm{cm^{-1}}$. For the M1250 chip, the laser is switched on for 0.30~s and off for 0.33~s at each wavenumber. The difference between the on- and off-state signals constitutes one spectral data point, thereby suppressing slow $1/f$ noise and signal drift. The same timing is used for the T1000 chip at atmospheric pressure. In vacuum, due to the longer thermal time constant of the T1000 chip (approximately 90~ms), 1.00~s on and 1.03~s off are required, making this configuration more susceptible to low-frequency noise and drift. For each configuration, at least 9 of the 10 recorded spectra are used.

\subsection{Step amplitude, normalization, and baseline noise}
The bridge signals of the sample and the reference chip are processed identically. Each signal $y(t)$ is low-pass filtered with a fourth-order Bessel filter with a cut-off frequency of 7~Hz, applied forward and backward to avoid a phase delay. The step amplitude at the $k$-th wavenumber is obtained from the filtered signal $y_\mathrm{F}$ at both the switch-on time $t_k^\mathrm{on}$ and the switch-off time $t_k^\mathrm{off}$,
\begin{equation}
\begin{split}
\Delta V(\tilde{\nu}_k)=\frac{1}{2}\Big[&y_\mathrm{F}(t_k^\mathrm{on}+t_\mathrm{a})-y_\mathrm{F}(t_k^\mathrm{on}-t_\mathrm{b})\\
&+y_\mathrm{F}(t_k^\mathrm{off}-t_\mathrm{b})-y_\mathrm{F}(t_k^\mathrm{off}+t_\mathrm{a})\Big],
\end{split}
\label{eq:step_amplitude}
\end{equation}
with $t_\mathrm{b}=0.05$~s and $t_\mathrm{a}=0.20$~s. These settings were chosen from a systematic comparison of filters and sampling times as the setting with the lowest LoD jointly for all chips, while keeping the crosstalk between neighboring wavenumbers below 1\,\%. The power-corrected spectrum is the ratio of the step amplitudes of the sample chip (S) and the reference chip (R) recorded in the same scan,
\begin{equation}
V_\mathrm{n}(\tilde{\nu}_k)=\frac{\Delta V_\mathrm{S}(\tilde{\nu}_k)}{\Delta V_\mathrm{R}(\tilde{\nu}_k)},
\label{eq:power_correction}
\end{equation}
which removes the wavenumber dependence of the EC-QCL output power and its drift between scans. Each spectrum is then smoothed with a Savitzky-Golay filter (9 points, second order), which reduces white noise by a factor of about 0.5 and the PS peak height by less than 4\,\%, and a first-order baseline fitted outside 1480 to 1510~$\mathrm{cm^{-1}}$ is subtracted.

For each wavenumber, the standard deviation $\sigma(\tilde{\nu})$ is calculated across the recorded spectra. The baseline noise $\sigma_\mathrm{baseline}$ is then determined from the mean variance within the baseline region from 1520 to 1540~$\mathrm{cm^{-1}}$:
\begin{equation}
\sigma_\mathrm{baseline}
=
\sqrt{
\frac{1}{N}
\sum_{\tilde{\nu}_i \in [1520,1540]}
\sigma^2(\tilde{\nu}_i)
},
\label{eq:baseline_std}
\end{equation}
where $N$ is the number of spectral points within the baseline region.

\subsection{Spectral roughness}
The spectral roughness $\rho_\mathrm{spec}$ (Eq.~(8) and Table~II of the main text) is evaluated on the single full spectra of Fig.~5 of the main text and of Fig.~\ref{fig:raw_t1000}. The uncorrected sample signal $\Delta V_\mathrm{S}$ and the normalized signal $V_\mathrm{n}$ are processed identically and without smoothing. A fourth-order polynomial baseline, fitted outside 1430 to 1465, 1480 to 1510, and 1550 to 1620~$\mathrm{cm^{-1}}$, is subtracted. $\rho_\mathrm{spec}$ is the root mean square of the second difference $b_{j+1}-2b_j+b_{j-1}$ of the baseline-corrected spectrum $b_j$ over the $N=21$ points between 1520 and 1540~$\mathrm{cm^{-1}}$, divided by the PS peak height at 1493~$\mathrm{cm^{-1}}$.

\subsection{Uncorrected spectra of the T1000 chip}
\begin{figure}[htb]
    \centering
    \includegraphics[width=\linewidth]{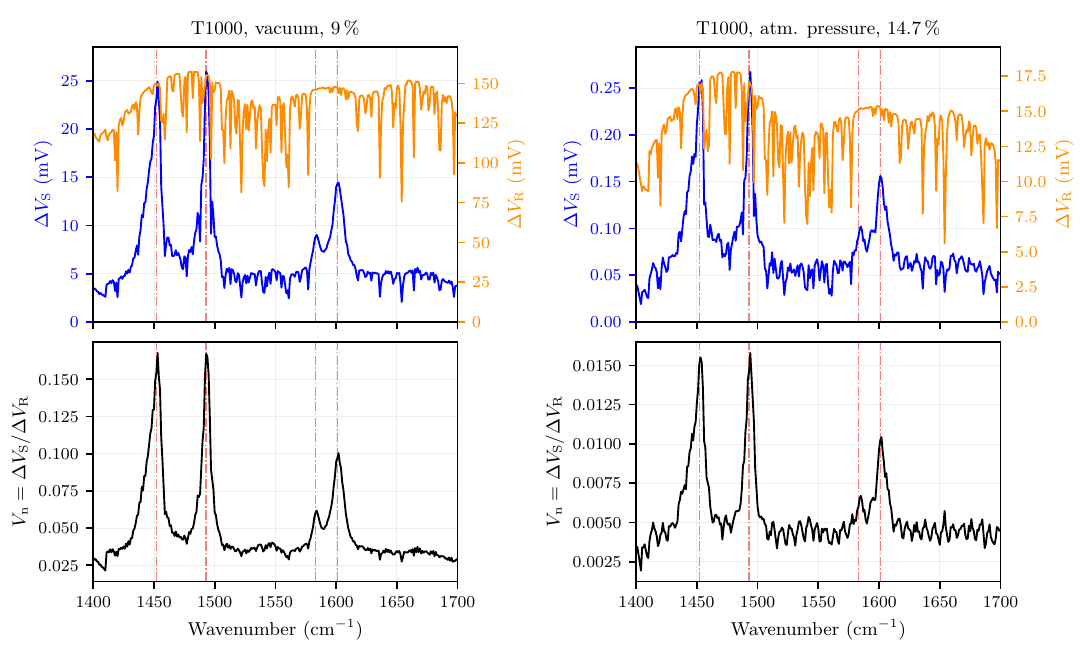}
    \caption{Uncorrected EC-QCL spectra of 10\,ng PS measured with the T1000 chip in vacuum (left, duty cycle 9\,\%) and at atmospheric pressure (right, duty cycle 14.7\,\%). Top: step amplitudes of the sample chip $\Delta V_\mathrm{S}$ (blue, left axis) and of the reference chip $\Delta V_\mathrm{R}$ (orange, right axis) at the lock-in output. Bottom: ratio $V_\mathrm{n}=\Delta V_\mathrm{S}/\Delta V_\mathrm{R}$. No smoothing and no baseline correction are applied. The step size is 1~$\mathrm{cm^{-1}}$. Dash-dotted lines: PS absorption bands.}
    \label{fig:raw_t1000}
\end{figure}

Figure~\ref{fig:raw_t1000} shows the uncorrected EC-QCL spectra of the T1000 chip that correspond to the spectra of the M1250 chip in Fig.~5 of the main text.

\section{Sampling of polystyrene nanoparticles}\label{sec:sampling}
A piezoelectric nanodroplet dispenser (PIPEJET nanoDispenser, BioFluidix-Hamilton, Freiburg, Germany) equipped with polyimide capillaries of 200\,$\mu$m inner diameter (PJ-20010) was used to deposit 10\,nL droplets onto the perforated area of individual chips. A short segment of Tygon tubing (VM-20053-1) was attached to the capillary to facilitate sample loading, and the stroke velocity was set to 90\,$\mu$m/ms.

A volume of 10\,nL of the polystyrene (PS) dispersion was deposited at the center of each chip. With a dispersion concentration of $1000\,\mathrm{\mu g/mL}$, this corresponds to a deposited PS mass of $10\,\mathrm{ng}$.

\begin{figure}[htb]
    \centering
    \captionsetup[subfigure]{position=top,singlelinecheck=off,justification=raggedright}
    
    \subfloat[]{\includegraphics[width=0.3\columnwidth]{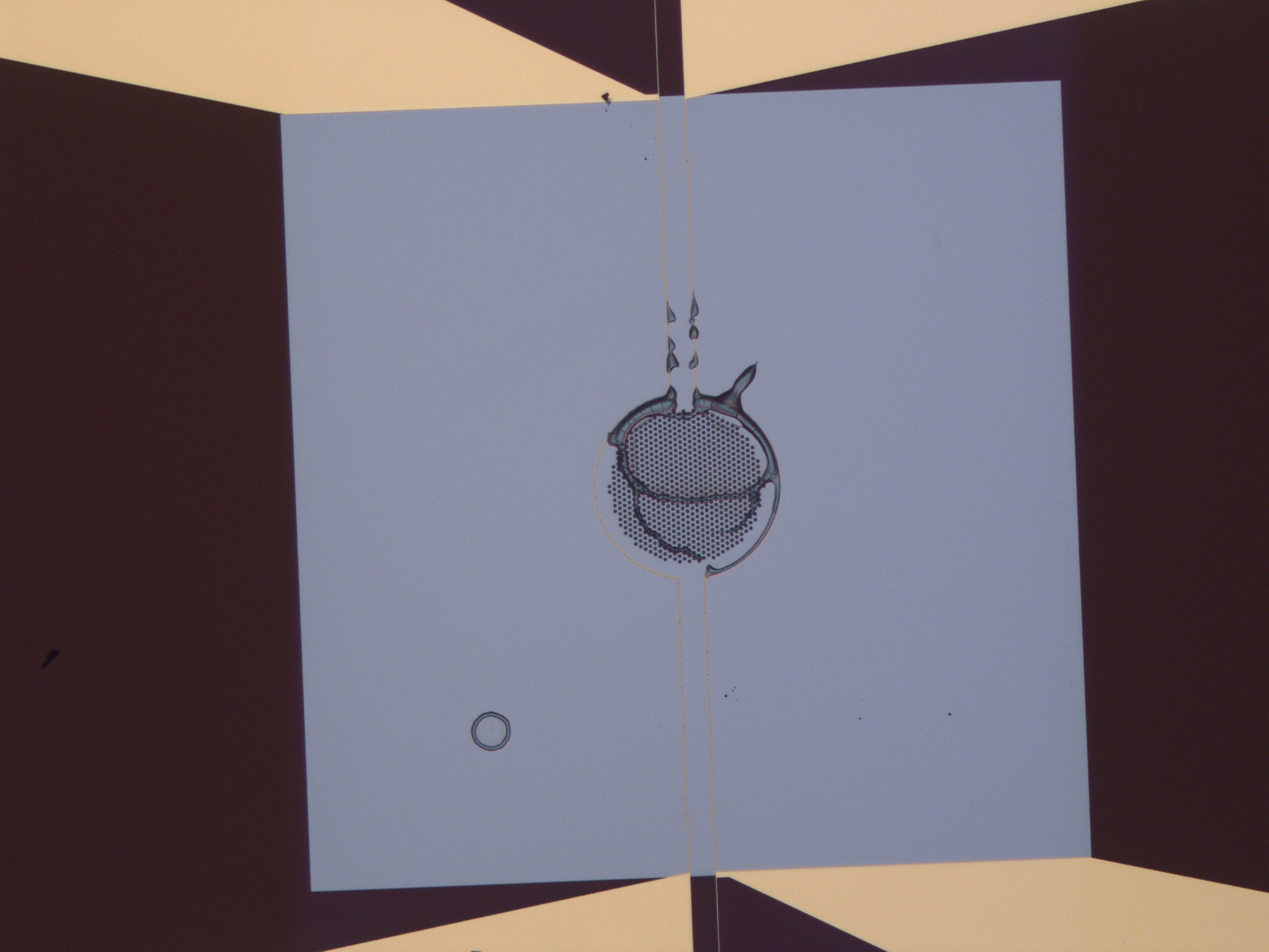}} \vspace{0.1cm}
    \subfloat[]{\includegraphics[width=0.3\columnwidth]{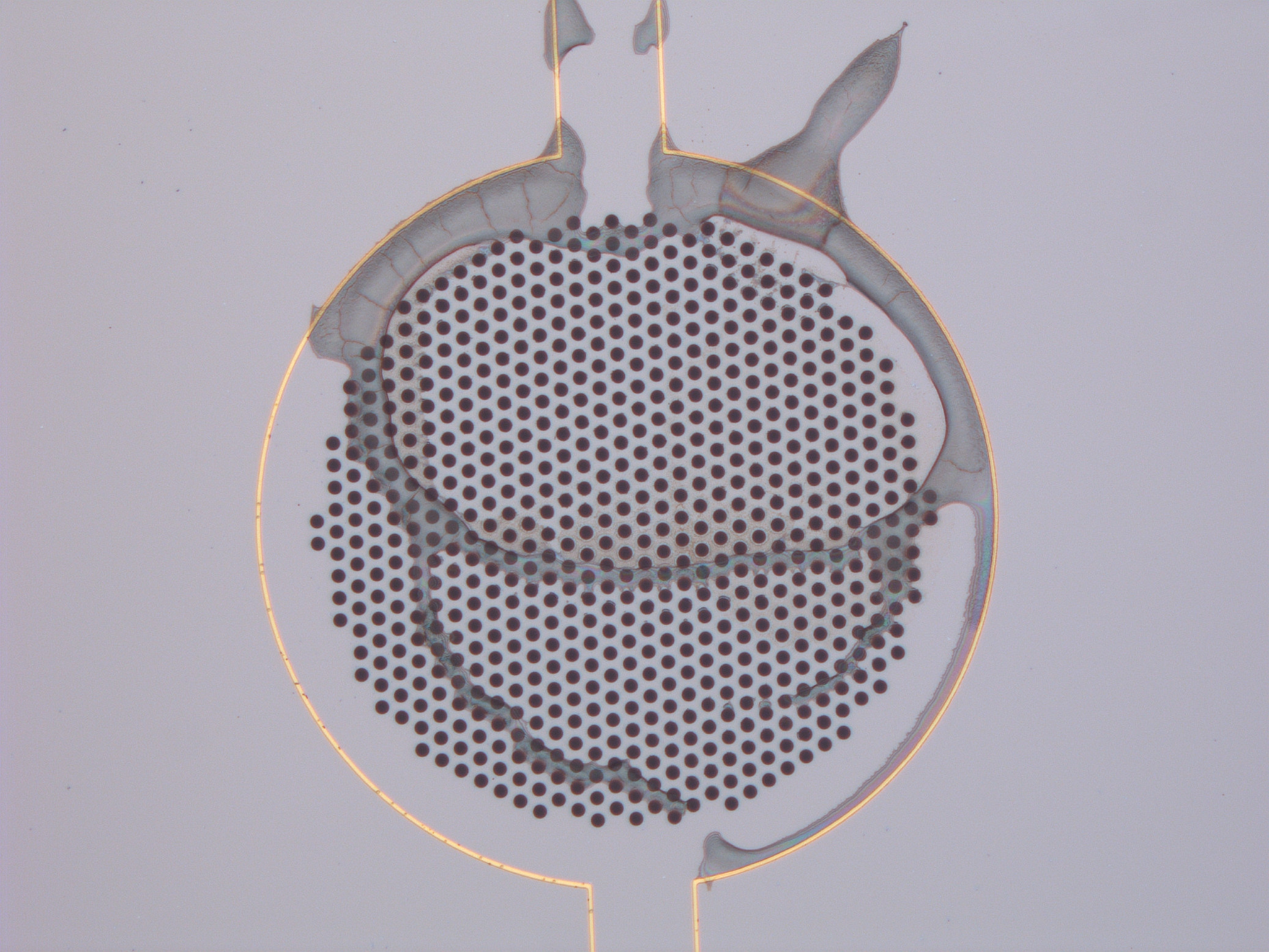}} \vspace{0.1cm}
    \subfloat[]{\includegraphics[width=0.3\columnwidth]{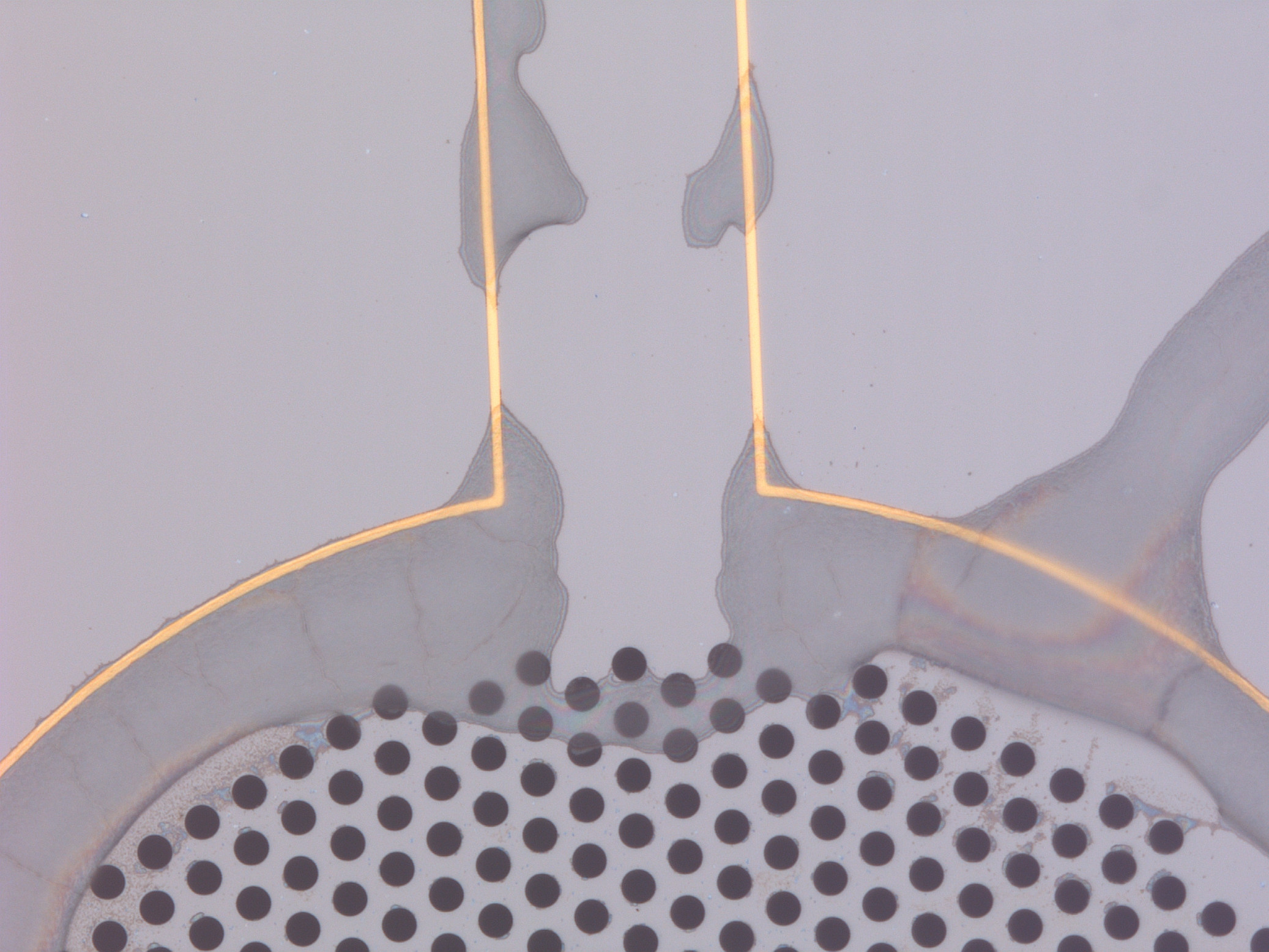}}

    \subfloat[]{\includegraphics[width=0.3\columnwidth]{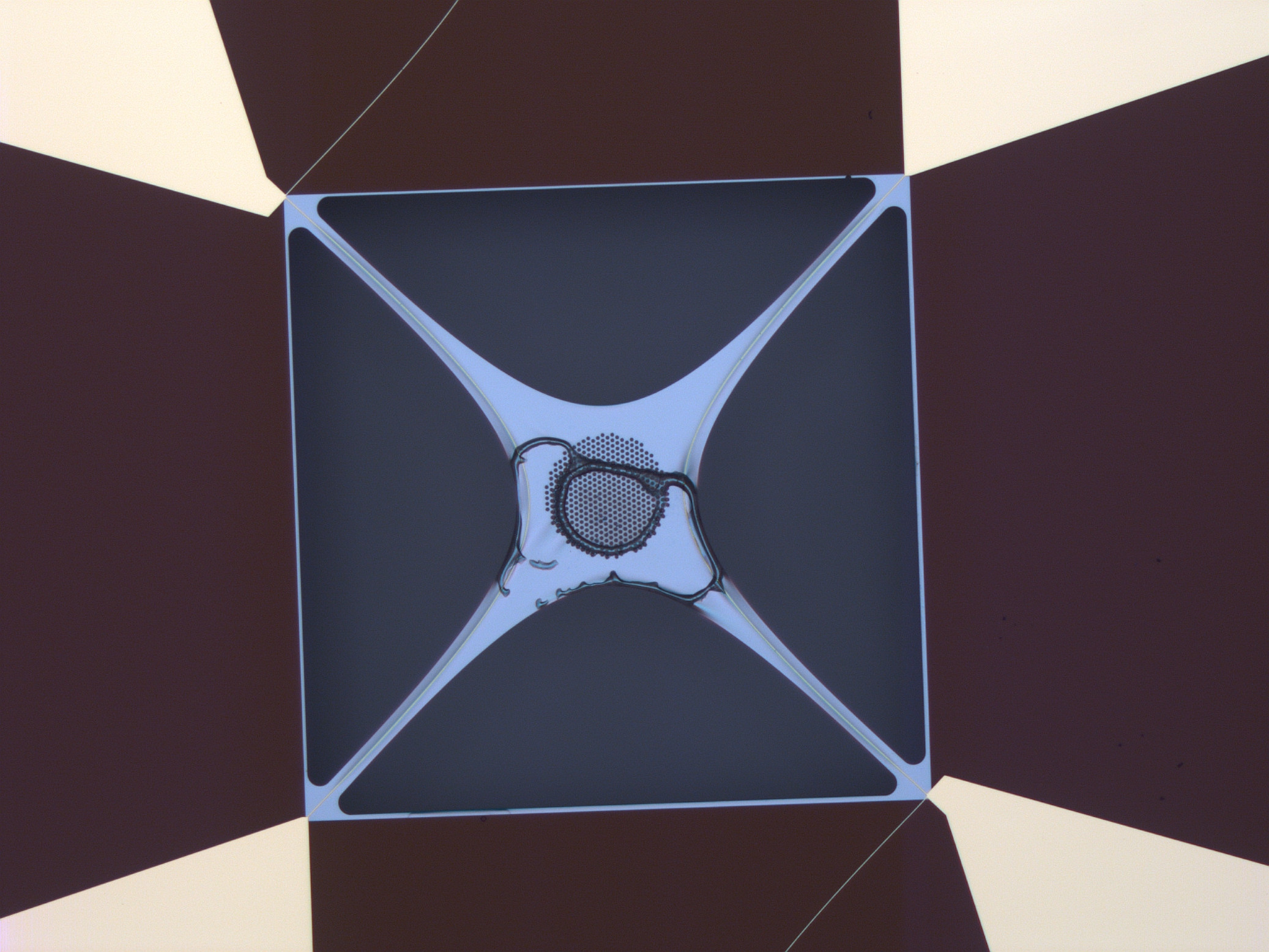}} \vspace{0.1cm}
    \subfloat[]{\includegraphics[width=0.3\columnwidth]{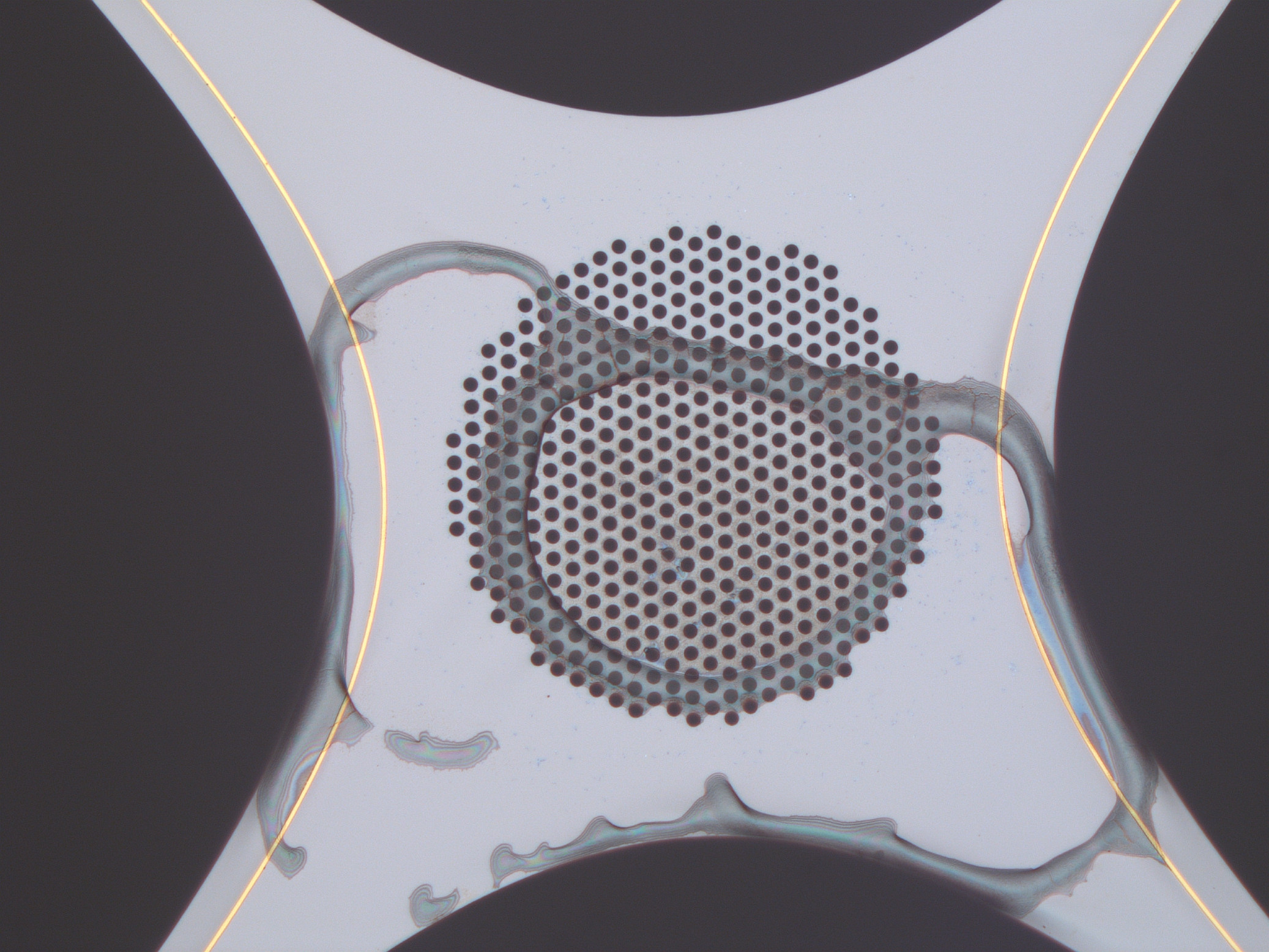}} \vspace{0.1cm}
    \subfloat[]{\includegraphics[width=0.3\columnwidth]{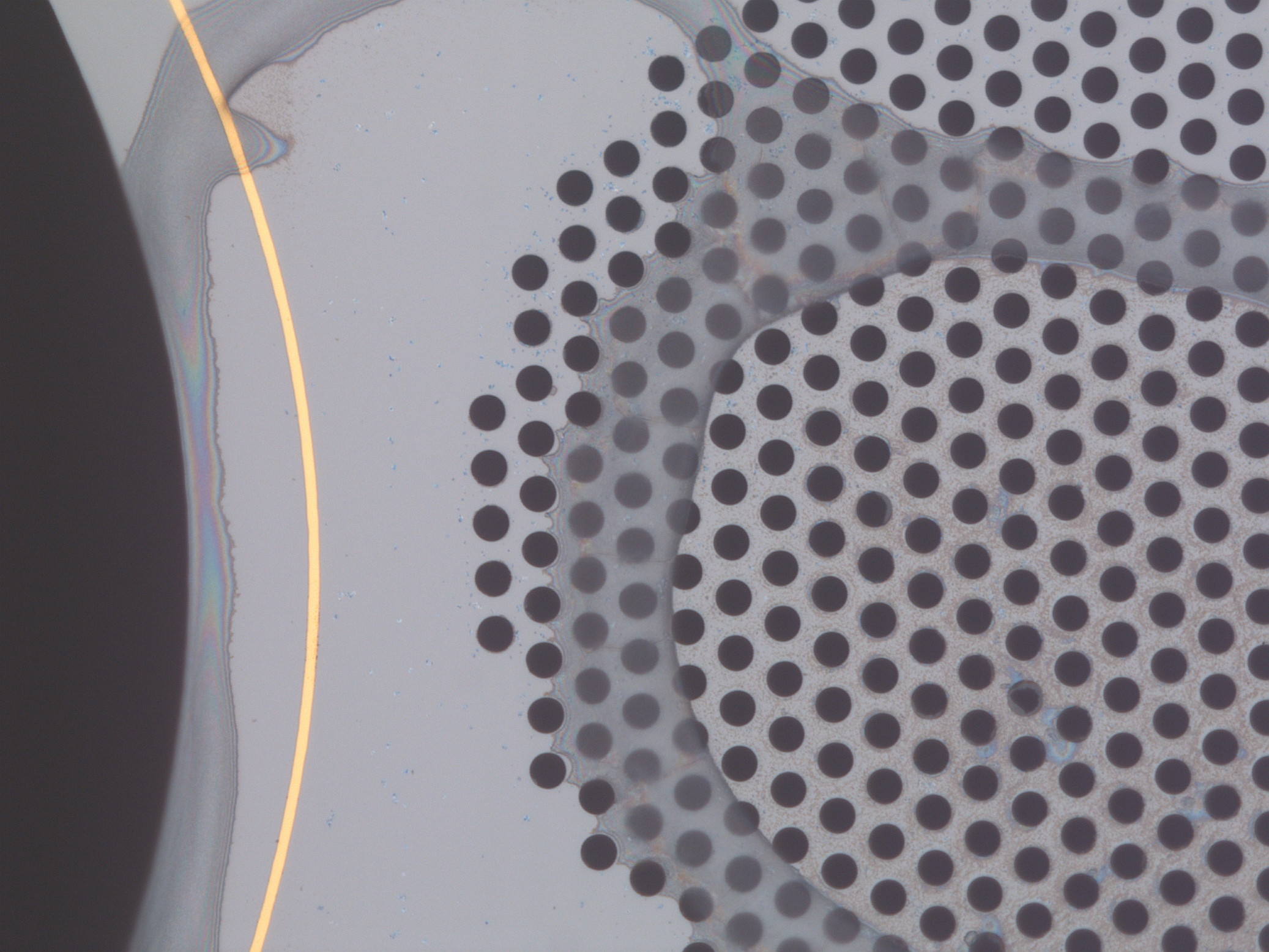}}

    \caption{Microscope images of sampled chips. (a)-(c) M1250. (d)-(f) T1000.}
    \label{fig:micro}
\end{figure}

This sampling protocol follows the procedure established by~\cite{timarac2026picogram}, where the same piezoelectric nanodroplet dispensing set-up and sample mass were employed. Their calibration measurements
($n=3$, 95\% C.L.) show only a few percent variation in the peak amplitudes, demonstrating that the sampling procedure yields high reproducibility.
Microscope images of the sampled chips are shown in Fig.~\ref{fig:micro}.

\section{Spectra used for the limit of detection}\label{sec:lodspec}
\begin{figure}
    \centering
    \includegraphics[width=\linewidth]{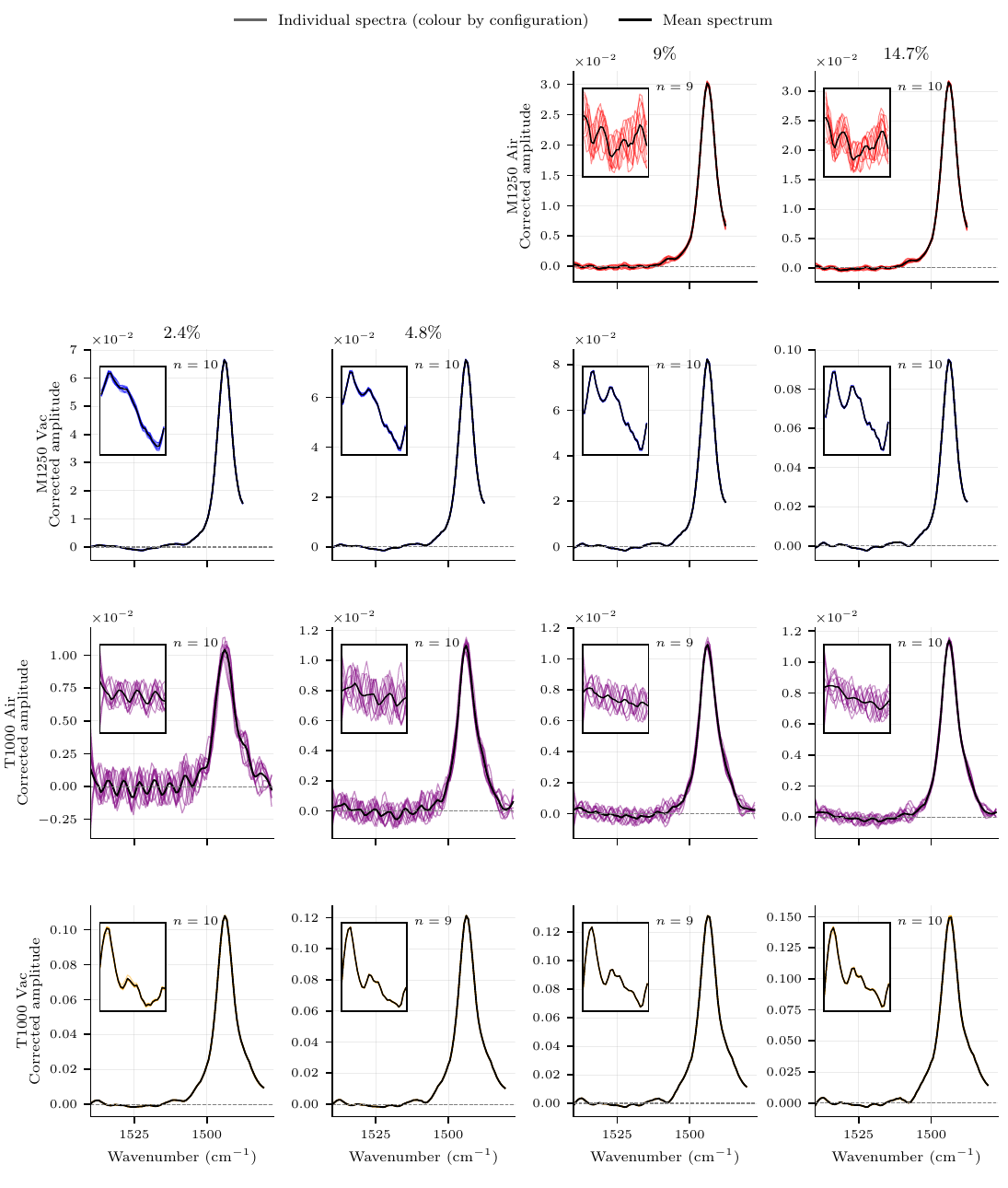}
    \caption{Power-corrected EC-QCL spectra of the M1250 and T1000 chips at different duty cycles under vacuum and atmospheric conditions, recorded with the balanced setup and processed as described in Sec.~\ref{sec:proc} (matched reference, Savitzky-Golay smoothing with 9 points and second order, first-order baseline correction). For each configuration, at least nine spectra are used ($n$ given in each panel). The individual spectra are shown in color and the mean spectrum in black. Insets: baseline region from 1520 to 1540~cm$^{-1}$ used for the LoD, with enlarged vertical scale.}
    \label{fig:placeholder}
\end{figure}

Figure~\ref{fig:placeholder} shows all power-corrected EC-QCL spectra used to determine the LoD and the peak repeatability (Fig.~8 of the main text).

\section{Estimation of the noise under illumination}\label{sec:resnoise}
Figure~7 of the main text shows the noise of the balanced EC-QCL measurement for the M1250 chip at a duty cycle of 9\,\% in vacuum. The residual noise is obtained from the recorded time traces by cutting every step of each scan on its own trigger and subtracting the scaled average of all repeated scans at the same step, so that the deterministic photothermal response is removed and the scan-to-scan noise under illumination remains. Its amplitude spectral density (Welch estimate, Hann window, 50\,\% overlap, 0.6~Hz resolution, average over at least nine scans) is shown as input-referred value in nV/$\sqrt{\mathrm{Hz}}$, i.e., the lock-in output divided by the gain of the instrumentation amplifier ($G = 182$), and normalized to the step amplitude of the respective chip. The laser-off level is obtained from the time trace recorded before the scan; it is reliable above about 1~Hz.

\FloatBarrier
\bibliography{bibliography}